\documentclass[%
 reprint,
 superscriptaddress,
 floatfix,
 amsmath,amssymb,
 nofootinbib,
 aps,
 prd,        
]{revtex4-2}

\usepackage{graphicx}
\graphicspath{{figures/}}
\usepackage[utf8]{inputenc}
\usepackage[T1]{fontenc}
\usepackage{dcolumn}
\usepackage{multirow}
\def\selectlanguage#1{}
\usepackage{bm}
\usepackage{silence}
\DeactivateWarningFilters[endfloats]
\usepackage{hyperref}

\newcommand{\sigz}{\sigma_z}
\newcommand{\aiso}{\alpha_{\rm iso}}
\newcommand{\aap}{\alpha_{\rm AP}}
\newcommand{\Mpch}{\,h^{-1}\,{\rm Mpc}}
\newcommand{\recsym}{RecSym}
\newcommand{\desilike}{\textsc{desilike}}
\newcommand{\abacus}{\textsc{Abacus}}
\newcommand{\summit}{\textsc{Summit}}

\begin{document}

\title{BAO reconstruction in the presence of photometric redshift uncertainty}

\author{Tianrui~Wu}
\email{twu2@arizona.edu}
\affiliation{Department of Physics, University of Arizona, Tucson, AZ 85721, USA}

\author{Enrique~Paillas}
\affiliation{Instituto de Estudios Astrof\'isicos, Facultad de Ingenier\'ia y Ciencias, Universidad Diego Portales, Av. Ej\'ercito Libertador 441, Santiago, Chile}

\author{Tim~Eifler}
\affiliation{Department of Physics, University of Arizona, Tucson, AZ 85721, USA}
\affiliation{Department of Astronomy \& Steward Observatory, University of Arizona, Tucson, AZ 85721, USA}

\begin{abstract}
Density-field reconstruction improves baryon acoustic oscillation (BAO) measurements, but redshift uncertainty suppresses radial modes used to estimate displacements. To guide analyses of surveys with photometric redshifts, we test standard reconstruction using \abacus\summit\ mock catalogs with added Gaussian redshift errors and number densities motivated by the Spectro-Photometer for the History of the Universe, Epoch of Reionization, and Ices Explorer (SPHEREx). We fit two-point correlation functions before and after reconstruction. For redshift errors up to $\sigma_z/(1+z) = 0.003$, reconstruction improves the precision of the isotropic BAO dilation by up to $50\%$ in sufficiently dense samples. We also find that applying a displacement field estimated from the highest-precision sample to lower-precision samples does not consistently improve their BAO constraints, because that sample is too sparse in our mocks. We identify $\sigma_z/(1+z) \lesssim 0.003$ and $\bar nP_0 \gtrsim 0.4$, where $\bar n$ is the number density and $P_0$ is a characteristic galaxy power on BAO scales, as an approximate operating range for standard reconstruction. These limits inform sample selection and reconstruction choices for future photometric surveys.
\end{abstract}
\maketitle


\section{Introduction}
\label{sec:intro}

Baryon acoustic oscillations (BAO) arise from sound waves that propagated through the photon--baryon plasma before recombination~\cite{peebles_primeval_1970,sunyaev_small-scale_1970,bond_statistics_1987}. Their characteristic scale is the comoving sound horizon at the baryon drag epoch, $r_d$~\cite{eisenstein_bao_1998}. This scale is imprinted in galaxy clustering and provides a standard ruler, as its apparent size across and along the line of sight can constrain the transverse comoving distance and the Hubble distance, respectively~\cite{seo_probing_2003,frieman_dark_2008,weinberg_observational_2013}. Combined with an external calibration of $r_d$, BAO measurements can provide an accurate expansion history up to $z \sim 3$~\cite{collaboration_desi_2025,herreraalcantar_multiz_2026}. Since the first detections in galaxy clustering in 2005~\cite{eisenstein_detection_2005,cole_2df_2005}, BAO have become a principal probe of cosmological distances and dark energy~\cite{beutler_6df_2011,alam_clustering_2017,kazin_wigglez_2014,alam_completed_2021,abbott_des_y6_bao_2024}.

Spectroscopic surveys such as the Dark Energy Spectroscopic Instrument (DESI)~\cite{desicollaboration_desi_2016} measure galaxy redshifts with an uncertainty $\sigz$ that satisfies $\sigz/(1+z) \lesssim 2\times10^{-4}$~\cite{desi_dr1_release_2025} and have reached percent-level BAO distance constraints~\cite{collaboration_desi_2025-1,collaboration_desi_2025}. Photometric surveys observe larger samples, but their photometric redshift (photo-$z$) errors smear clustering along the line of sight, which removes radial BAO information and leaves mainly the transverse distance scale~\cite{seo_probing_2003,blake_bridle_2005,ross_optimized_2017}. The smearing also lowers the clustering signal relative to shot noise, so the BAO precision depends on both the redshift uncertainty and the number density~\cite{chavesmontero_effect_2018}. The acoustic scale nevertheless remains measurable in photometric samples~\cite{padmanabhan_clustering_2007,carnero_clustering_2012,seo_acoustic_2012,song_photometric_2024,ribeiro_cosmology_2025}, and Ref.~\cite{ishikawa_robustness_2023} recovered it in mocks with $\sigz/(1+z)$ up to $0.03$ using a three-dimensional correlation-function model that includes the photo-$z$ smearing.

\begin{figure}[!t]
\includegraphics[width=\columnwidth]{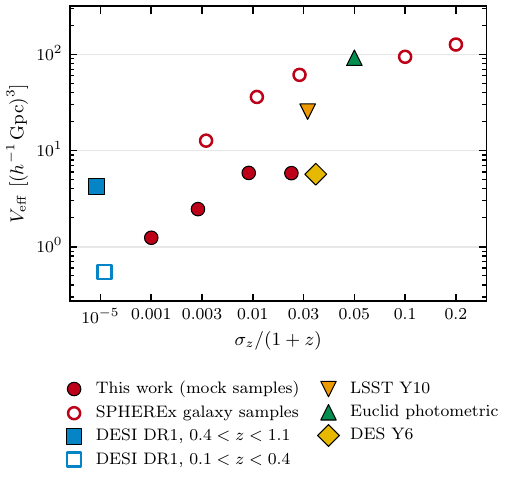}
\caption{\label{fig:survey_landscape}
Effective volume against fractional redshift uncertainty, $\sigma_z/(1+z)$, for SPHEREx and other spectroscopic and imaging surveys. Open circles show the five SPHEREx samples of the public forecast~\cite{spherex_public_products_v28}, over $30{,}000\,{\rm deg}^2$~\cite{feder_universe_2024} and $0 < z < 4.6$. Filled circles show the four photo-$z$ classes of this work (Sec.~\ref{sec:data:density}), summed over the five redshift bins and both Galactic caps of the mock footprint. Squares show the luminous red galaxies at $0.4 < z < 1.1$ (filled) and bright galaxies at $0.1 < z < 0.4$ (open) of DESI Data Release 1 (DR1)~\cite{collaboration_desi_2025-1}, at spectroscopic precision. Triangles show the year-10 lens sample of the Legacy Survey of Space and Time (LSST)~\cite{lsstdesc_srd_2018} and the Euclid photometric sample~\cite{euclidcollaboration_euclid_2020}, and the diamond shows the year-6 sample of the Dark Energy Survey (DES)~\cite{abbott_des_y6_bao_2024}. All effective volumes~\cite{tegmark_measuring_1997} use $P_0 = 10^4\,h^{-3}\,{\rm Mpc}^3$, the DESI DR1 value for luminous red galaxies, which approximates their power spectrum monopole at $k = 0.15\,h\,{\rm Mpc}^{-1}$~\cite{adame_desi_2025-1}.}
\end{figure}

The Spectro-Photometer for the History of the Universe, Epoch of Reionization, and Ices Explorer (SPHEREx)~\cite{dore_cosmology_2015,bock_spherex_2025} bridges the gap between traditional spectroscopic and photometric surveys. Launched in March 2025, SPHEREx uses linear-variable filters to observe the sky in 102 spectral bands spanning $0.75$ to $5.0\,\mu{\rm m}$, with resolving power $R = \lambda/\Delta\lambda \simeq 35$ to $130$~\cite{bock_spherex_2025}. Instead of using tomographic redshift bins, SPHEREx assigns each galaxy a redshift by fitting spectral templates jointly to these low-resolution spectra~\cite{stickley_empirical_2016}. The fit also estimates each galaxy's redshift uncertainty, $\sigz$, which depends on its spectral energy distribution and signal-to-noise ratio~\cite{feder_universe_2024}. To put SPHEREx in context, Fig.~\ref{fig:survey_landscape} compares the effective volume~\cite{tegmark_measuring_1997} and redshift precision of its galaxy samples with those of spectroscopic and photometric surveys.

Density-field reconstruction is one of the standard methods used to improve three-dimensional BAO constraints~\cite{eisenstein_improving_2007, padmanabhan_2_2012, weinberg_observational_2013, alam_completed_2021}. Nonlinear structure growth broadens the BAO peak, mainly through the differential bulk flows of galaxy pairs separated by the acoustic scale~\cite{eisenstein_robustness_2007,seo_bao_simulations_2005, padmanabhan_calibrating_2009}. Reconstruction estimates the large-scale displacement field from the smoothed galaxy density and partially reverses these flows, which reduces the damping of the BAO feature~\cite{padmanabhan_reconstructing_2009,white_reconstruction_2015,seo_nonlinear_2008,seo_high-precision_2010,mehta_galaxy_2011}. It has improved the BAO measurements of many spectroscopic surveys, including the Sloan Digital Sky Survey (SDSS), its extended Baryon Oscillation Spectroscopic Survey (eBOSS), and DESI~\cite{padmanabhan_2_2012,bautista_eboss_lrg_2021,collaboration_desi_2025-1}, and is part of the standard DESI BAO pipeline~\cite{paillas_optimal_2025}. For photometric samples, however, photo-$z$ errors suppress the radial modes used to estimate the displacements~\cite{chan_reconstructing_2024}, so reconstruction must be assessed for a density field that is both radially smeared and affected by shot noise~\cite{white_shot_2010,ding_theoretical_2018,chavesmontero_effect_2018}. 

Here we examine how different photo-$z$ errors and number density of galaxy samples affect BAO detection and the performance of the standard three-dimensional reconstruction procedure. We apply Gaussian redshift perturbations of fixed $\sigz/(1+z)$ to the \abacus\summit\ mocks to define the redshift precision classes, downsample each class to a SPHEREx-motivated target number density, and compare the pre- and post-reconstruction constraints on the BAO dilation parameters within each class. Having several precision classes also raises the question of which sample should be used to estimate the displacement field. More precise redshifts retain more radial information, while less precise samples usually contain more galaxies. We therefore also test cross-$\sigz$ sample reconstruction, in which displacements estimated from a more precise sample are applied to less precise ones, and compare it with reconstruction of each sample from its own displacements, which we call self-reconstruction.

The remainder of this paper is organized as follows. Section~\ref{sec:data} describes how we build the galaxy samples from the mock catalogs. Section~\ref{sec:methods} presents the procedures we use to measure clustering, perform BAO fitting, and constrain parameters. Section~\ref{sec:results} presents the resulting BAO constraints and the reconstruction gains. We discuss the implications for photometric surveys and some caveats in Sec.~\ref{sec:discussion} and conclude in Sec.~\ref{sec:conclusion}. The Appendix presents the robustness tests.


\section{Data}
\label{sec:data}

\subsection{DESI \abacus\summit\ mocks}
\label{sec:data:mocks}

We use the 25 public DESI Data Release 1 (DR1) \abacus\summit\ CutSky mocks~\cite{adame_desi_2025-1,ross_construction_2025}. These mocks are built from the base-resolution \abacus\summit\ $N$-body simulations~\cite{maksimova_abacussummit_2021,garrison_abacus_2021,garrison_euclid_2019,garrison_abacus_cosmos_2018,metchnik_fast_2009}, which follow $6912^3$ dark-matter particles of mass $m_p \simeq 2.1\times10^9\,h^{-1}M_\odot$ in periodic boxes of side $2000\Mpch$. Halos, identified with the CompaSO halo finder~\cite{hadzhiyska_compaso_2022}, are populated with galaxies using halo occupation distribution models implemented in \textsc{AbacusHOD}~\cite{yuan_abacushod_2022}. All realizations share the fiducial \texttt{c000} cosmology listed in Table~\ref{tab:cosmo}, which we also use to convert redshifts into comoving distances and to build the BAO template. Thus, every BAO dilation parameter has the true value $\alpha = 1$.

\begin{table}[t]
\caption{\label{tab:cosmo}Fiducial cosmology of the \abacus\summit\ \texttt{c000} simulations, the \textit{Planck} 2018 baseline $\Lambda$CDM model~\cite{planck_2018_vi}. The parameters $\Omega_m$ and $\sigma_8$ are derived.}
\begin{ruledtabular}
\begin{tabular}{lll}
Parameter & Value & Description \\
\hline
$h$                  & 0.6736                 & \parbox[t]{0.49\columnwidth}{\raggedright $H_0/(100\,{\rm km\,s^{-1}\,Mpc^{-1}})$\strut} \\
$\omega_b$           & 0.02237                & \parbox[t]{0.49\columnwidth}{\raggedright Baryon density, $\Omega_bh^2$\strut} \\
$\omega_{\rm cdm}$   & 0.1200                 & \parbox[t]{0.49\columnwidth}{\raggedright Cold dark matter density, $\Omega_{\rm cdm}h^2$\strut} \\
$n_s$                & 0.9649                 & \parbox[t]{0.49\columnwidth}{\raggedright Primordial spectral index\strut} \\
$A_s$                & $2.083 \times 10^{-9}$ & \parbox[t]{0.49\columnwidth}{\raggedright Primordial amplitude\strut} \\
$\sum m_\nu$         & 0.06                   & \parbox[t]{0.49\columnwidth}{\raggedright Sum of neutrino masses (eV)\strut} \\
$\Omega_m$           & 0.3152                 & \parbox[t]{0.49\columnwidth}{\raggedright Matter density parameter\strut} \\
$\sigma_8$           & 0.808                  & \parbox[t]{0.49\columnwidth}{\raggedright Matter fluctuation amplitude in $8\Mpch$ spheres\strut} \\
\end{tabular}
\end{ruledtabular}
\end{table}

We analyze the Bright Galaxy Survey (BGS) sample and the luminous red galaxy (LRG) sample from the complete version of these mocks~\cite{desi_dr1_mocks_2025}, which includes the DESI target selection and angular footprint but no fiber-assignment incompleteness. We also remove the DESI correction weights for imaging systematics, redshift failures, and fiber-assignment completeness~\cite{ross_construction_2025}. The BGS sample spans $0.1 \leq z < 0.4$ and the LRG sample spans $0.4 \leq z < 1.0$. We truncate the LRG sample at $z = 1.0$, below the $z = 1.1$ upper edge of the DESI analysis~\cite{collaboration_desi_2025-1}, to align with a bin boundary of the SPHEREx density targets (Sec.~\ref{sec:data:density}).

\subsection{Modeling redshift uncertainty}
\label{sec:data:smearing}

We add Gaussian photo-$z$ errors to the catalog redshift, which already includes the redshift-space distortion of each galaxy. Denoting that redshift by $z_{\rm spec}$, we write the observed redshift as
\begin{equation}
z_{\rm phot} = z_{\rm spec} + \sigma_0(1+z_{\rm spec})\,\epsilon,
\label{eq:photoz_smear}
\end{equation}
where $\epsilon \sim \mathcal N(0,1)$ is a standard normal random variable and $\sigma_0 \equiv \sigma_z/(1+z)$ takes the values $0$, $0.001$, $0.003$, $0.01$, and $0.03$, which define five redshift precision classes (hereafter $\sigma_0$ classes).\footnote{The SPHEREx cosmology forecasts and public galaxy-density products divide galaxies into five samples according to the fractional redshift uncertainties estimated from spectral template fitting, with upper boundaries at $\sigz/(1+z) = 0.003$, $0.01$, $0.03$, $0.1$, and $0.2$~\cite{dore_cosmology_2015,heinrich_measuring_2024,spherex_public_products_v28}.} Each galaxy receives a single independent, random $\epsilon$, reused for every nonzero $\sigma_0$, so that only the amplitude of its error changes between $\sigma_0$ classes.

The values $\sigma_0 = 0.003$, $0.01$, and $0.03$ correspond to the upper boundaries of the three most precise SPHEREx quality bins. We also include a $\sigma_0 = 0.001$ class and an unperturbed $\sigma_0 = 0$ spectroscopic baseline to see the behavior of samples with high redshift precision. The galaxies in the data catalogs are perturbed, and the random catalogs are matched to the radial distribution of the selected galaxies (Sec.~\ref{sec:data:density}).

Imposing hard redshift cuts at $z = 0.1$ and $z = 1.0$ before adding redshift errors would create one-sided boundary leakage, with galaxies scattering out of the sample and none scattering in. Therefore, before adding redshift errors, we supplement each complete catalog with padding galaxies of the same tracer, taken from the parent catalog of potential targets from which the complete mocks are built~\cite{ross_construction_2025}. The padding galaxies pass the target selection, hardware-quality requirements, and imaging vetoes of DESI DR1 and, for BGS, the absolute-magnitude cut $M_r < -21.5$ of the DESI DR1 sample~\cite{adame_desi_2025-1}. We add the padding galaxies within $\Delta z = 0.30$ of each sample's redshift boundaries and outside that sample's redshift range. No padding galaxies are added to the $\sigma_0 = 0$ sample.

\subsection{Redshift bins and number density}
\label{sec:data:density}

We split the samples into five redshift bins, $0.1 \leq z < 0.2$, $0.2 \leq z < 0.4$, $0.4 \leq z < 0.6$, $0.6 \leq z < 0.8$, and $0.8 \leq z < 1.0$. We refer to them as BGS1, BGS2, LRG1, LRG2, and LRG3 (Table~\ref{tab:baseline_density}), adapting the DESI DR1 naming convention~\cite{collaboration_desi_2025-1}. A galaxy is assigned to a redshift bin by its observed redshift $z_{\rm phot}$ of Eq.~\eqref{eq:photoz_smear}.

For $\sigma_0 = 0.003$, $0.01$, and $0.03$, the density targets are the number densities of the matching SPHEREx samples 1, 2, and 3 in the corresponding redshift bins of the public SPHEREx forecast table~\cite{spherex_public_products_v28}. For $0.1 \leq z < 0.2$ we use the density of the SPHEREx bin $0.0 \leq z < 0.2$. To simulate the tradeoff between redshift precision and number density, we set the target density of the $\sigma_0 = 0.001$ sample to one-quarter of the $\sigma_0 = 0.003$ target, while the $\sigma_0 = 0$ sample keeps its full mock density to serve as a reference without redshift errors and to validate the pipeline against DESI DR1 (Sec.~\ref{sec:results:recon}).

\begin{figure*}
\includegraphics[width=\textwidth]{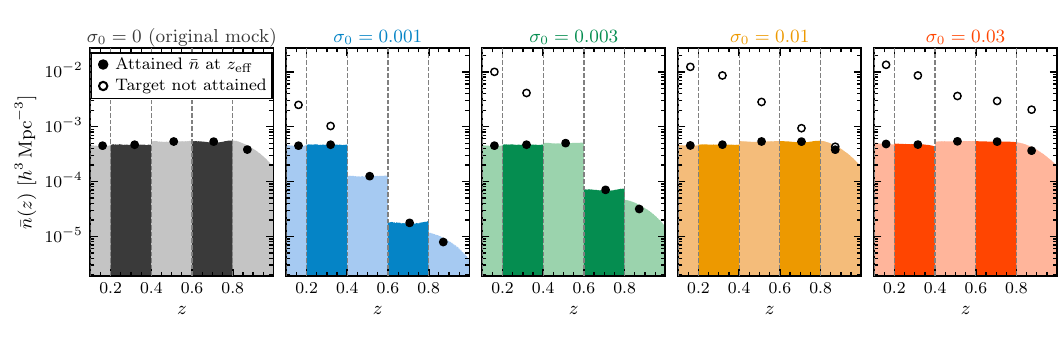}
\caption{\label{fig:baseline_nz}Number density of the main samples as a function of observed redshift, averaged over the 25 realizations, with one panel per $\sigma_0$ class. Alternating shades mark redshift bins, and dashed lines mark the bin edges. Filled circles mark the mean density of each bin at its effective redshift, and open circles mark the target density where it exceeds the attained density.}
\end{figure*}

We select the same number of galaxies from each of the 25 realizations. If the target number density exceeds what the mocks can provide, then the attained density is lower than the target and is set by the realization with the fewest available galaxies. Figure~\ref{fig:baseline_nz} shows the radial distributions of the selected samples, and Table~\ref{tab:baseline_density} lists their mean densities together with the effective redshift and growth rate of each bin (Sec.~\ref{sec:methods:recon}).

\begin{table*}[t]
\caption{\label{tab:baseline_density}Mean comoving number density of the selected samples in each redshift bin, in units of $10^{-4}\,h^3\,{\rm Mpc}^{-3}$, averaged over the bin volume and both Galactic caps. The upper block lists the main samples of Sec.~\ref{sec:data:density}, one per $\sigma_0$ class. The lower block lists the three $\sigma_0$ classes of the partitioned samples of Sec.~\ref{sec:data:partition}, used for cross-$\sigz$ sample reconstruction. The last two columns give the effective redshift and growth rate, for the main samples at $\sigma_0 = 0$ and for the partitioned samples at $\sigma_0 = 0.003$. Across the $\sigma_0$ classes they change by less than $0.003$ and $0.002$, respectively, in the main samples and by less than $0.011$ and $0.004$ in the partitioned samples.}
\begin{ruledtabular}
\begin{tabular}{lccccccc}
Bin & $\sigma_0 = 0$ & $0.001$ & $0.003$ & $0.01$ & $0.03$ & $z_{\rm eff}$ & $f$ \\
\hline
\multicolumn{8}{l}{Main samples} \\
BGS1 ($0.1 \leq z < 0.2$) & 4.499 & 4.498 & 4.503 & 4.543 & 4.832 & 0.160 & 0.616 \\
BGS2 ($0.2 \leq z < 0.4$) & 4.687 & 4.687 & 4.689 & 4.696 & 4.711 & 0.318 & 0.691 \\
LRG1 ($0.4 \leq z < 0.6$) & 5.361 & 1.252 & 5.010 & 5.366 & 5.407 & 0.510 & 0.762 \\
LRG2 ($0.6 \leq z < 0.8$) & 5.336 & 0.176 & 0.705 & 5.337 & 5.334 & 0.706 & 0.817 \\
LRG3 ($0.8 \leq z < 1.0$) & 3.826 & 0.079 & 0.316 & 3.804 & 3.650 & 0.872 & 0.852 \\
\hline
\multicolumn{8}{l}{Partitioned samples} \\
BGS1 & --- & --- & 1.250 & 1.592 & 1.857 & 0.159 & 0.616 \\
BGS2 & --- & --- & 0.908 & 1.889 & 1.893 & 0.317 & 0.690 \\
LRG1 & --- & --- & 0.383 & 2.141 & 2.978 & 0.508 & 0.762 \\
LRG2 & --- & --- & 0.097 & 1.275 & 3.926 & 0.699 & 0.815 \\
LRG3 & --- & --- & 0.049 & 0.665 & 2.935 & 0.871 & 0.852 \\
\end{tabular}
\end{ruledtabular}
\end{table*}

For the random catalogs, we fit a smoothing spline to the mean redshift distribution of the selected galaxies across all 25 realizations, binned in $\Delta z = 0.002$. We then thin the existing random catalog to match this distribution, with 50 times as many randoms as selected galaxies. The resulting random catalogs follow the ensemble-mean radial distribution while keeping random shot noise negligible.

\subsection{Partitioned samples for cross-\texorpdfstring{$\sigz$}{sigma\_z} sample reconstruction}
\label{sec:data:partition}

Each main sample constructed above draws from the full mock catalog, so a given galaxy can appear in multiple $\sigma_0$ classes. A realistic data catalog instead assigns each galaxy to a single quality bin. To test cross-$\sigz$ sample reconstruction, we therefore build a second sample set in which every realization is divided into disjoint $\sigma_0$ classes with $\sigma_0 = 0.003$, $0.01$, and $0.03$, so that no galaxy appears in more than one class.

We scale all classes in a bin by a common factor so that the $\sigma_0$ classes keep their forecast proportions while using no more galaxies in total than are available in any realization. Because this partitioning further limits the achievable density of each class, we use the partitioned samples only for cross-$\sigz$ sample reconstruction, where sample independence is required.

We assign galaxies to $\sigma_0$ classes uniformly at random within each redshift bin and then give each galaxy a redshift error drawn with the $\sigma_0$ of its class. The random catalog of each class is thinned in the same way (Sec.~\ref{sec:data:density}), to a target predicted by convolving the parent distribution with the error kernel of the class, and the final densities agree with this prediction to within $0.2\%$.

\looseness=-1 Table~\ref{tab:baseline_density} lists the resulting densities, which are lower than the SPHEREx forecast for the same classes by factors of $6$ to $80$. The $\sigma_0 = 0.003$ class is the sparsest, with densities between $0.05\times10^{-4}$ and $1.25\times10^{-4}\,h^3\,{\rm Mpc}^{-3}$, and it provides the displacement field. The $\sigma_0 = 0.01$ and $0.03$ classes are the target samples shifted by this field.


\section{Methods}
\label{sec:methods}

\begin{figure}[!t]
\includegraphics[width=\columnwidth]{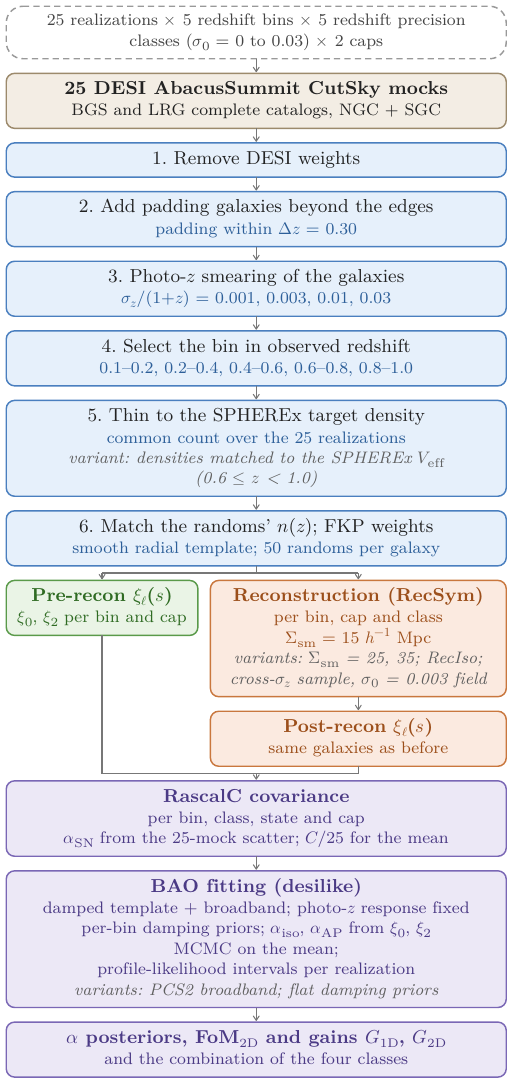}
\caption{\label{fig:baseline_pipeline}Analysis pipeline. Steps $1$ to $6$ build the selected galaxy and random catalogs, and the same selected galaxies are then measured before and after reconstruction, which is done separately in each redshift bin and in each of the North and South Galactic caps (NGC and SGC). Variations in density, reconstruction, and fitting choices are shown in gray italic text (Secs.~\ref{sec:results:matched} and~\ref{sec:results:cross} and the Appendix).}
\end{figure}

\subsection{Two-point correlation function}
\label{sec:methods:2pcf}

Figure~\ref{fig:baseline_pipeline} summarizes the analysis pipeline. We convert sky positions and observed redshifts into comoving coordinates with the fiducial cosmology of Table~\ref{tab:cosmo}, using \textsc{cosmoprimo}~\cite{cosmoprimo}. We measure the correlation function $\xi(s,\mu)$, where $s$ is the pair separation and $\mu$ the cosine of the angle between the pair and the line of sight through the pair midpoint, with \textsc{pycorr}~\cite{pycorr,sinha_corrfunc_2020}. We use the Landy--Szalay estimator~\cite{landy_szalay_1993} before reconstruction and its shifted-random form after reconstruction~\cite{padmanabhan_2_2012,white_reconstruction_2015}, and combine the two Galactic caps at the level of pair counts. We count pairs in bins of $1\Mpch$, rebin the counts to $4\Mpch$, and compute the monopole and quadrupole for the fits. Each galaxy and random point receives the Feldman--Kaiser--Peacock (FKP) weight $w_{\rm FKP} = 1/(1 + \bar n P_0)$~\cite{feldman_fkp_1994}, where $\bar n$ is the final density of its bin and cap, and $P_0 = 7000\,h^{-3}\,{\rm Mpc}^3$ for BGS and $10{,}000\,h^{-3}\,{\rm Mpc}^3$ for LRG, the values used in DESI DR1~\cite{adame_desi_2025-1}. Because $P_0$ is fixed for each tracer, we also use $\bar n P_0$, the ratio of $P_0$ to the shot-noise power $1/\bar n$, to compare the densities of the samples.

\subsection{Density-field reconstruction}
\label{sec:methods:recon}

We summarize the reconstruction procedure here and refer to Refs.~\cite{eisenstein_improving_2007,padmanabhan_2_2012,burden_efficient_2014,burden_reconstruction_2015,white_reconstruction_2015,paillas_optimal_2025} for a detailed description. In the Zel'dovich approximation~\cite{zeldovich_gravitational_1970} with linear redshift-space distortions~\cite{kaiser_clustering_1987}, the large-scale displacement field $\bm\Psi$ satisfies~\cite{nusser_prediction_1994,padmanabhan_2_2012}
\begin{equation}
\nabla\cdot\bm\Psi +
\frac{f}{b_{\rm rec}}\nabla\cdot[(\bm\Psi\cdot\hat{\bm r})\hat{\bm r}]
= -\frac{\delta_g}{b_{\rm rec}},
\label{eq:recon}
\end{equation}
where $f$ is the linear growth rate of structure, $b_{\rm rec}$ is the linear galaxy bias, $\hat{\bm r}$ is the unit vector along the line of sight, and $\delta_g$ is the redshift-space galaxy overdensity smoothed with the Gaussian kernel $S(k) = \exp(-k^2\Sigma_{\rm sm}^2/2)$. For our main analysis, we adopt $\Sigma_{\rm sm} = 15\Mpch$, the DESI DR1 value for BGS and LRG~\cite{paillas_optimal_2025}.

We solve Eq.~\eqref{eq:recon} using the iterative fast Fourier transform algorithm of Refs.~\cite{burden_efficient_2014,burden_reconstruction_2015} as implemented in \textsc{pyrecon}~\cite{pyrecon}, adopting the DESI DR1 settings~\cite{paillas_optimal_2025}. We keep the \textsc{pyrecon} default floor of $0.01$ random objects per smoothed mesh cell, below which the density contrast is set to zero. We adopt the \recsym\ convention~\cite{white_reconstruction_2015,paillas_optimal_2025}, in which both galaxies and randoms are shifted by $-\bm\Psi - f(\bm\Psi\cdot\hat{\bm r})\hat{\bm r}$, so the reconstructed field retains the linear redshift-space distortions.

We compute a separate displacement field for each sample of a particular realization, redshift bin, Galactic cap, and $\sigma_0$ class, using only the galaxies and randoms selected in that sample. Because bin assignment is fixed by the observed redshift before reconstruction, the pre- and post-reconstruction correlation functions use the same objects and differ only through the displacements. For every $\sigma_0$ class, we fix the linear galaxy bias to the DESI DR1 values, $b_{\rm rec} = 1.5$ for BGS and $b_{\rm rec} = 2.0$ for LRG~\cite{paillas_optimal_2025}. We compute $f$ from the fiducial cosmology at the effective redshift $z_{\rm eff}$ of each bin and class, defined as in Ref.~\cite{collaboration_desi_2025-1}, and list both in Table~\ref{tab:baseline_density}.

For cross-$\sigz$ sample reconstruction, we estimate the displacement field from the $\sigma_0 = 0.003$ class of the partitioned samples (Sec.~\ref{sec:data:partition}) in each redshift bin and cap at $\Sigma_{\rm sm} = 25\Mpch$, a larger smoothing scale suited to the strongly smeared $\sigma_0 = 0.01$ and $0.03$ targets, and apply that displacement field to these targets and their randoms with identical procedures. We use the same smoothing scale for their self-reconstruction.

\subsection{BAO modeling}
\label{sec:methods:fitting}

\subsubsection{Configuration-space template}
\label{sec:methods:template}

We fit the correlation-function multipoles with a damped BAO template using \desilike~\cite{desilike}. We decompose the fiducial linear power spectrum, $P_{\rm lin}$, into a smooth (no-wiggle) component $P_{\rm nw}$, obtained with the peak-average method~\cite{brieden_model-agnostic_2022}, and an oscillating (wiggle) component $P_{\rm w} = P_{\rm lin} - P_{\rm nw}$. The anisotropic power spectrum template is
\begin{align}
P(k,\mu) = {}&\frac{(b_1+f\mu^2)^2P_{\rm nw}(k)}{[1+(k\mu\Sigma_s)^2/2]^2} + (b_1+f\mu'^2)^2P_{\rm w}(k')\nonumber\\
&\times\exp\left[-\frac{k'^2}{2}
\left(\mu'^2\Sigma_\parallel^2+(1-\mu'^2)\Sigma_\perp^2\right)\right],
\label{eq:damping}
\end{align}
where $b_1$ is the linear bias, $f$ the growth rate of the fiducial cosmology at $z_{\rm eff}$, $\Sigma_\parallel$ and $\Sigma_\perp$ the nonlinear damping scales of the BAO feature along and across the line of sight~\cite{eisenstein_robustness_2007,seo_improved_2007}, and $\Sigma_s$ the Fingers-of-God (FoG) damping scale of the smooth component~\cite{peacock_reconstructing_1994}. The Kaiser factor $b_1 + f\mu^2$~\cite{kaiser_clustering_1987} applies after reconstruction as well, since the \recsym\ convention keeps the linear redshift-space distortions (Sec.~\ref{sec:methods:recon}). The oscillating term is evaluated at the coordinates $(k',\mu')$ of the true cosmology, obtained from the observed $(k,\mu)$ by rescaling the wavevector components along and across the line of sight by $1/\alpha_\parallel$ and $1/\alpha_\perp$, which encodes the Alcock--Paczy\'nski distortion~\cite{alcock_evolution_1979,ballinger_measuring_1996}. 

We parametrize the dilations by the isotropic and anisotropic combinations $\aiso = (\alpha_\parallel\alpha_\perp^2)^{1/3}$ and $\aap = \alpha_\parallel/\alpha_\perp$, where $\alpha_\parallel$ and $\alpha_\perp$ are the ratios of $D_H/r_d$ and $D_M/r_d$ at $z_{\rm eff}$ to their fiducial values~\cite{chen_baryon_2024,collaboration_desi_2025-1}, with $D_H = c/H(z)$ the Hubble distance and $D_M$ the transverse comoving distance. The two combinations measure $D_V/r_d$ and $D_H/D_M$ relative to their fiducial values, with $D_V = (zD_M^2D_H)^{1/3}$~\cite{eisenstein_detection_2005}. Table~\ref{tab:priors} lists the priors.

We project the template onto Legendre multipoles $P_\ell(k)$, Hankel transform these into the model multipoles $\xi_\ell(s)$ for $\ell = 0$, $2$, and $4$~\cite{xu_2_2012,chen_baryon_2024,collaboration_desi_2025-1,paillas_optimal_2025}, and add a configuration-space polynomial broadband that absorbs residual deviations from linear theory~\cite{xu_2_2012},
\begin{equation}
B_\ell(s) = a_{\ell,-2}s^{-2} + a_{\ell,-1}s^{-1} + a_{\ell,0}, \quad \ell = 0, 2, 4.
\label{eq:broadband}
\end{equation}
We fit only the monopole and quadrupole, in 26 bins of width $4\Mpch$ between $48$ and $152\Mpch$, so each data vector has 52 elements. The model hexadecapole still enters the fit, because we average the model, including the broadband, over the $1\Mpch$ bins inside each fitted bin with the measured random-random ($RR$) counts at each $\mu$ as weights, and this $RR$ window mixes the multipoles. The constant hexadecapole term of the broadband is orthogonal to the fitted multipoles and is dropped, and we marginalize the remaining eight coefficients when sampling the posterior.

\subsubsection{Photo-\texorpdfstring{$z$}{z} response}
\label{sec:methods:photoz}

Independent Gaussian radial errors smooth the galaxy field along the line of sight~\cite{seo_probing_2003,chan_general_photoz_2022}. At the effective redshift of a sample, the comoving scatter of one galaxy is
\begin{equation}
\sigma_r = \frac{c\,\sigma_0(1+z_{\rm eff})}{H(z_{\rm eff})},
\label{eq:photoz_radial}
\end{equation}
so the galaxy field is multiplied by $\exp[-(k\mu\sigma_r)^2/2]$ and its power spectrum by
\begin{equation}
K_{\rm phot}(k,\mu) = \exp[-(k\mu\sigma_r)^2].
\label{eq:photoz_power}
\end{equation}

We multiply the full template of Eq.~\eqref{eq:damping}, both the smooth and the oscillating terms, by $K_{\rm phot}(k,\mu)$ before projecting it onto multipoles~\cite{seo_probing_2003,chavesmontero_effect_2018,ishikawa_robustness_2023}. Since $\sigma_r$ is fixed by Eq.~\eqref{eq:photoz_radial} for each redshift bin and $\sigma_0$ class, this introduces no free parameter. We evaluate $K_{\rm phot}$ in the observed coordinates of the fiducial cosmology, because the redshift errors scatter galaxies in observed redshift. Unlike the oscillating term, $K_{\rm phot}$ therefore does not rescale with $\alpha_\parallel$ and $\alpha_\perp$. We use the same response before and after reconstruction, since the shifts do not change the radial scatter of each galaxy.

The redshift errors damp the BAO feature along the line of sight separately from $\Sigma_\parallel$. At the true value of the dilations, $\aiso = \aap = 1$, the two Gaussian factors acting on the oscillating term combine into the total radial damping
\begin{equation}
\Sigma_{\parallel,{\rm tot}}^2 \equiv \Sigma_\parallel^2 + 2\sigma_r^2,
\label{eq:radial_total}
\end{equation}
where $\sqrt2\sigma_r$ is the scatter of a galaxy pair, listed in Table~\ref{tab:priors}. Since $2\sigma_r^2$ is fixed, the Gaussian prior on $\Sigma_\parallel$ covers only the nonlinear displacements. For $\alpha_\parallel \neq 1$, Eq.~\eqref{eq:radial_total} is only approximate, because $K_{\rm phot}$ does not rescale with the dilations. We therefore apply $K_{\rm phot}$ as a separate factor rather than absorbing it into $\Sigma_\parallel$.

\begin{table*}[t]
\caption{\label{tab:priors}Priors of the BAO fits. Here $\mathcal U(x_1,x_2)$ is a flat prior between $x_1$ and $x_2$, and $\mathcal N(m,s)$ a Gaussian prior with mean $m$ and standard deviation $s$. Damping scales are in $h^{-1}\,{\rm Mpc}$ and restricted to nonnegative values. The lower block lists the mean $\bar\Sigma$ and standard deviation $\delta\Sigma$ of the damping priors in each redshift bin, which apply before and after reconstruction, for every $\sigma_0$ and for self- and cross-$\sigz$ sample reconstruction. The last four columns give the pair scatter of the redshift errors, $\sqrt2\sigma_r$ with $\sigma_r$ from Eq.~\eqref{eq:photoz_radial}, for each $\sigma_0$, which is fixed in the fits.}
\begin{ruledtabular}
\begin{tabular}{lll}
Parameter & Prior or fixed value & Description \\
\hline
$\aiso$ & $\mathcal U(0.8,1.2)$ & Isotropic dilation \\
$\aap$ & $\mathcal U(0.8,1.2)$ & Anisotropic dilation \\
$b_1$ & $\mathcal U(0.2,4)$ & Linear bias of the template amplitude \\
$\Sigma_\perp$ & $\mathcal N(\bar\Sigma_\perp,\delta\Sigma_\perp)$ & Transverse nonlinear damping \\
$\Sigma_\parallel$ & $\mathcal N(\bar\Sigma_\parallel,\delta\Sigma_\parallel)$ & Radial nonlinear damping \\
$\Sigma_s$ & $\mathcal N(2,4)$ & FoG damping scale \\
Broadband coefficients & Unbounded; treated analytically & Eight coefficients per fit \\
\end{tabular}
\end{ruledtabular}
\vspace{0.6em}
\begin{ruledtabular}
\begin{tabular}{lcccccccc}
 & & & & & \multicolumn{4}{c}{$\sqrt2\sigma_r$ for $\sigma_0 =$} \\
Bin & $\bar\Sigma_\perp$ & $\delta\Sigma_\perp$ & $\bar\Sigma_\parallel$ & $\delta\Sigma_\parallel$ & $0.001$ & $0.003$ & $0.01$ & $0.03$ \\
\hline
BGS1 & 6.0 & 3.0 & 13.0 & 9.0 & 4.5 & 13.6 & 45.3 & 136.0 \\
BGS2 & 5.0 & 3.0 & 9.0 & 6.0 & 4.7 & 14.1 & 47.1 & 141.3 \\
LRG1 & 5.0 & 4.0 & 8.0 & 7.0 & 4.8 & 14.4 & 48.1 & 144.3 \\
LRG2 & 5.0 & 3.0 & 8.0 & 6.0 & 4.8 & 14.5 & 48.2 & 144.7 \\
LRG3 & 6.0 & 5.0 & 9.0 & 7.0 & 4.8 & 14.3 & 47.8 & 143.5 \\
\end{tabular}
\end{ruledtabular}
\end{table*}

\subsubsection{Damping priors}
\label{sec:methods:priors}

We place one Gaussian prior on each of $\Sigma_\perp$ and $\Sigma_\parallel$ in each redshift bin and share it across all $\sigma_0$ classes, both reconstruction states, and self- and cross-$\sigz$ sample reconstruction (Table~\ref{tab:priors}). Following the DESI analyses~\cite{chen_baryon_2024,andrade_validation_2025}, we base the priors on the damping predicted for each bin, $\sigma_0$ class, and reconstruction state from the residual displacement $[1-S(k)]\,\bm\Psi$ and the shot noise~\cite{padmanabhan_reconstructing_2009,white_reconstruction_2015,chen_baryon_2024},
\begin{align}
\Sigma_\perp^c&= \sqrt{\Sigma_{\rm rec}^2 + \Sigma_{\rm shot}^2},\label{eq:transverse_center}\\
\Sigma_\parallel^c&= (1+f)\,\Sigma_\perp^c,\nonumber\\
\Sigma_{\rm rec}^2&= \frac{2}{3}\int\frac{\mathrm dk}{2\pi^2}
[1-S(k)]^2P_{\rm lin}(k,z_{\rm eff})[1-j_0(kr_d)],\nonumber\\
\Sigma_{\rm shot}^2&= \frac{2}{3b_{\rm rec}^2\bar n}\int\frac{\mathrm dk}{2\pi^2}
S^2(k)[1-j_0(kr_d)],\nonumber
\end{align}
where $j_0$ is the spherical Bessel function of order zero, $\bar n$ the final density of the sample, and $1+f$ the linear-theory elongation of the displacements along the line of sight~\cite{seo_improved_2007}. Before reconstruction we take the limit $S(k) \to 0$, in which the shot-noise term vanishes and $\Sigma_\perp^c$ becomes the damping of the full displacement field.

Because one prior serves every analysis in a bin, we set its mean $\bar\Sigma$ and standard deviation $\delta\Sigma$ so that the range $\bar\Sigma\pm\delta\Sigma$ covers the predictions of all these analyses, which differ in $\sigma_0$ class, reconstruction state, density, smoothing scale, and displacement source, together with their offsets from the damping measured in the mocks. The standard deviation is at least $2\Mpch$ for $\Sigma_\perp$ and $4\Mpch$ for $\Sigma_\parallel$. For the cross-$\sigz$ sample targets, the covered predictions include an approximate one computed from the displacement field of the source.

\subsection{Covariance and shot-noise calibration}
\label{sec:methods:covariance}

We generate semi-analytical, semi-empirical covariance matrices with \textsc{RascalC}~\cite{philcox_rascalc_2020,rashkovetskyi_semi-analytical_2025} for every redshift bin, $\sigma_0$ class, and reconstruction state, as well as for each cross-$\sigz$ sample measurement. \textsc{RascalC} evaluates the covariance of the correlation function in the Gaussian approximation, which keeps the terms built from the two-point function and neglects the connected three- and four-point functions. It integrates the two-point terms over the random catalog, so the covariance includes the survey geometry, the weights, and the Poisson shot noise of each sample~\cite{oconnell_large_2016,philcox_rascalc_2020}. In each Galactic cap, the calculation uses the mean correlation function of the 25 realizations together with the randoms and pair counts of the first realization, and the cap covariances are combined with the same weights as the measured estimator, with the two caps treated as independent as in the DESI analysis~\cite{rashkovetskyi_semi-analytical_2025}. The redshift errors and the density selection therefore enter the covariance through the measured clustering and the random catalogs.

\textsc{RascalC} does not compute the non-Gaussian contributions. Instead, it rescales the shot-noise terms by a parameter $\alpha_{\rm SN}$, which mimics their effect~\cite{oconnell_large_2016,oconnell_large_2019,rashkovetskyi_semi-analytical_2025}. We fit one value of $\alpha_{\rm SN}$ for each measurement by maximizing the Gaussian likelihood of its 25 data vectors~\cite{oconnell_large_2016}. With 52 elements and only 25 data vectors, their sample covariance is singular, so we use the data vectors only for this calibration and invert the \textsc{RascalC} matrix itself. Fits to individual realizations use the covariance $C$ directly, whereas fits to the mean data vector across the 25 realizations use $C/25$. Across the 1250 fits to individual realizations, the mean reduced $\chi^2$ is $1.05$ for $38$ degrees of freedom.

\subsection{Inference}
\label{sec:methods:inference}

We fit every realization and the mean data vector by minimizing $\chi^2$ with \textsc{iminuit}~\cite{dembinski_iminuit_2025}, the Python interface of \textsc{Minuit}~\cite{james_minuit_1975}, through \desilike. For every fit we compute profile-likelihood intervals, over which $\chi^2$ rises by $1$ above its minimum, with the Minos routine of \textsc{Minuit}. We call such an interval \textit{valid} when both of its limits exist and neither lies at a prior bound. For the mean data vector, we also sample the posterior distribution using the Markov chain Monte Carlo code \textsc{emcee}~\cite{foreman-mackey_emcee_2013}, running four independently seeded ensembles of 40 walkers. We use the convergence threshold of Ref.~\cite{adame_desi_2025}. The analysis code was written with the assistance of AI tools and is validated by a test suite (see the AI Use Disclosure).

For each dilation parameter, we quantify the effect of reconstruction by the one-dimensional gain
\begin{equation}
G_{\rm 1D} \equiv \frac{1/\sigma_{\rm post}}{1/\sigma_{\rm pre}},
\label{eq:gain}
\end{equation}
where $\sigma$ is the posterior standard deviation for fits to the mean data vector, or the half-width of the profile-likelihood interval for individual realizations and for the matched samples of Sec.~\ref{sec:results:matched}. The subscripts denote its value before (pre) and after (post) reconstruction. Values above $1$ indicate tighter constraints after reconstruction. For the constraint on both dilations together we use a two-dimensional figure of merit defined in analogy with that of the Dark Energy Task Force~\cite{albrecht_report_2006},
\begin{equation}
\mathrm{FoM}_{\rm 2D} \equiv \frac{1}{\sqrt{\det\mathcal C_\alpha}},
\label{eq:joint_fom}
\end{equation}
where $\mathcal C_\alpha$ is the posterior covariance of $(\aiso,\aap)$, and we define the corresponding two-dimensional gain as
\begin{equation}
G_{\rm 2D} \equiv \mathrm{FoM}_{\rm 2D}^{\rm post}/\mathrm{FoM}_{\rm 2D}^{\rm pre}.
\label{eq:gain_2D}
\end{equation}
As in Ref.~\cite{paillas_optimal_2025}, we quote improvements in precision as the fractional reduction of $\sigma$, $1 - 1/G_{\rm 1D}$, in percent, and changes of $\mathrm{FoM}_{\rm 2D}$ as $G_{\rm 2D} - 1$.

\begin{figure*}
\includegraphics[width=\textwidth]{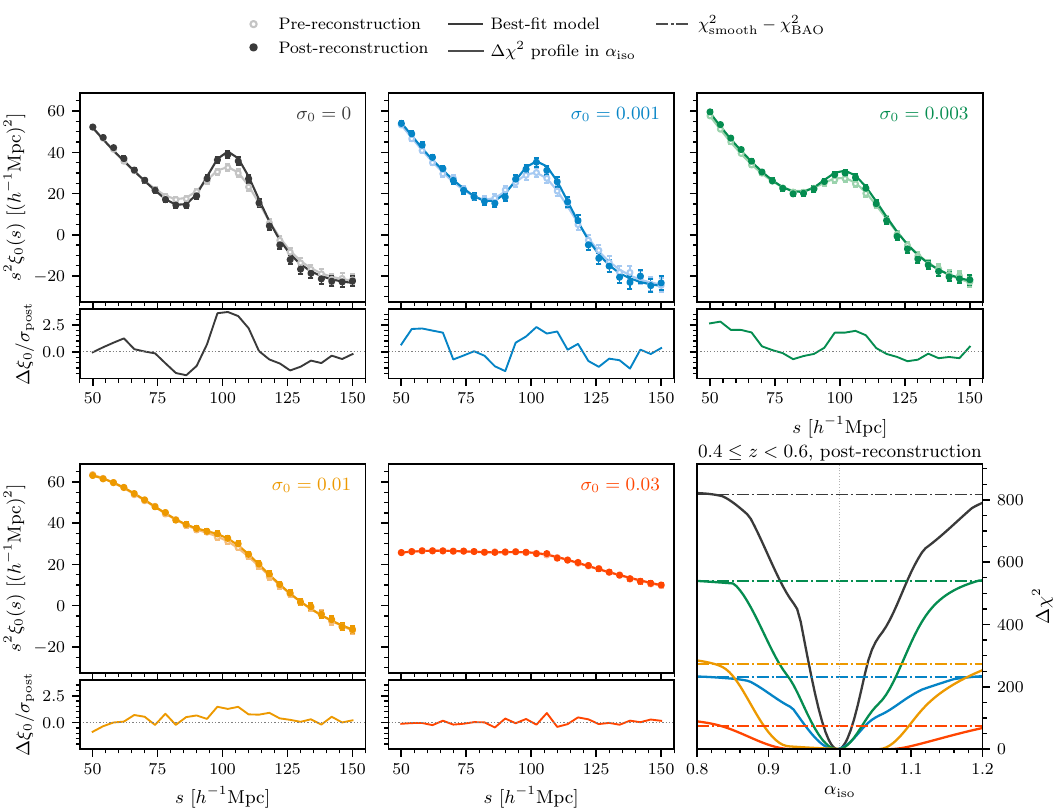}
\caption{\label{fig:cf}
Mean monopole of the 25 realizations in the $0.4 \leq z < 0.6$ bin for each $\sigma_0$, before (open circles) and after (filled circles) reconstruction, with errors from the post-reconstruction covariance of the mean. The lines show the best-fit models of the fits to the mean data vector. The narrow panels show the post- minus pre-reconstruction difference in units of the post-reconstruction error. The lower-right panel shows, for each $\sigma_0$ and from the fits to the mean data vector, the post-reconstruction profile of $\Delta\chi^2$ in $\aiso$, with all other parameters refitted at each fixed $\aiso$ (solid), and the detection statistic $\chi^2_{\rm smooth} - \chi^2_{\rm BAO}$ of Eq.~\eqref{eq:detection_proxy} (dot-dashed).}
\end{figure*}

In each redshift bin we also combine the $\sigma_0 > 0$ classes into one constraint. We leave out the classes whose profile-likelihood interval of $\aiso$ or $\aap$ reaches a prior bound before or after reconstruction (asterisks in Table~\ref{tab:gain}), since their posterior widths are limited by the prior. For each dilation $p \in \{\aiso,\aap\}$, the combined estimate is $\sum_i w^p_i\bar p_i$, where $\bar p_i$ is the posterior mean of class $i$ and the weights $w^p_i$ sum to one. The covariance of the combined $(\aiso,\aap)$ is
\begin{equation}
\mathcal C^{\rm comb}_{pq} = \sum_{i,j} w^p_i w^q_j\,\rho^{pq}_{ij}\,\sigma^p_i\sigma^q_j,
\label{eq:combined_cov}
\end{equation}
where $\sigma^p_i$ is the posterior standard deviation of $p$ in class $i$. Within one class ($i = j$), $\rho^{pq}_{ii}$ is the posterior correlation of $p$ and $q$. Because the main samples share galaxies and random draws, the estimates of different classes ($i \neq j$) are also correlated. A fit to the mean data vector does not measure this correlation, so we take $\rho^{pq}_{ij}$ from the best fits of the two classes to the same 25 realizations. The weights minimize $\mathcal C^{\rm comb}_{pp}$, which makes the combined estimate the best linear unbiased combination of the posterior means~\cite{sanchez_clustering_2017}. Any class assigned a negative weight is dropped. Because a galaxy belongs to several classes, the combination should not be interpreted as predictions for specific survey results, and we use it only to illustrate how the classes combine.

\begin{figure*}
\includegraphics[width=\textwidth]{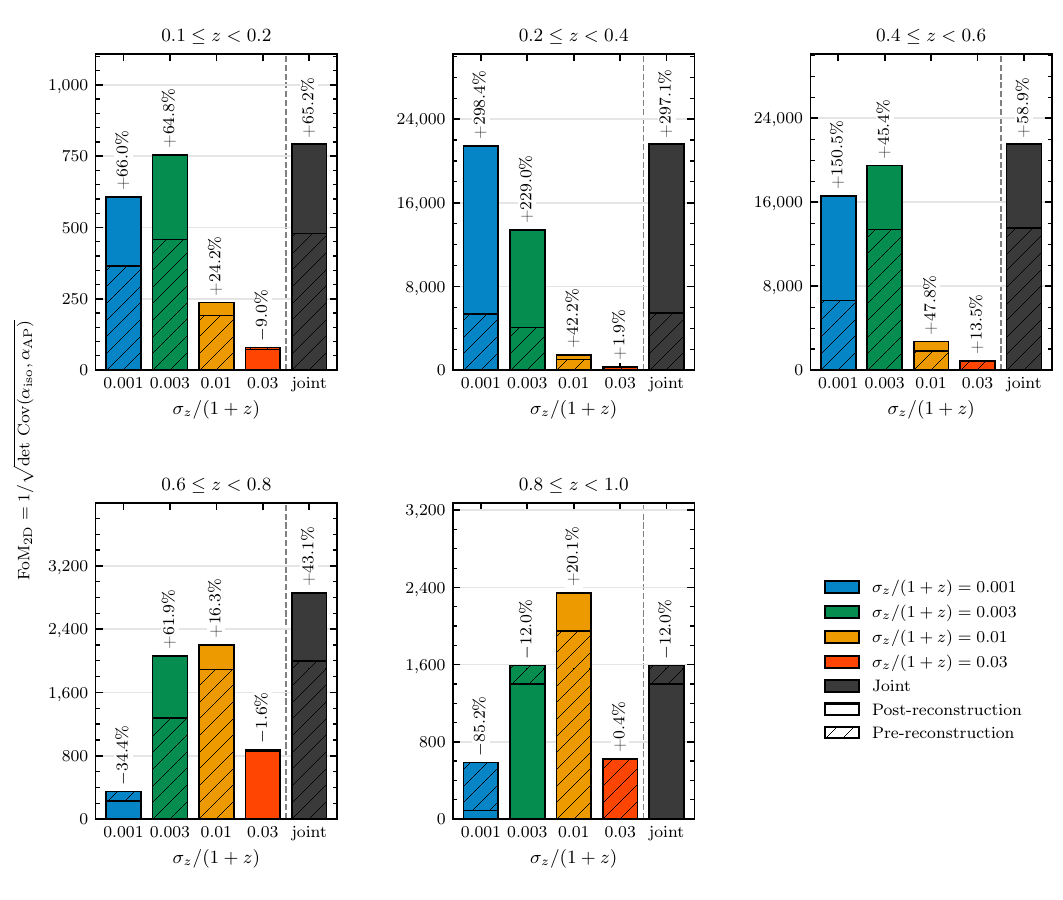}
\caption{\label{fig:fom_2d}Two-dimensional figure of merit (FoM) of Eq.~\eqref{eq:joint_fom} from the posterior of the mean data vector, before (hatched) and after (solid) reconstruction, for the four $\sigma_0 > 0$ classes. We also show the combination of posteriors that are not prior-limited in each redshift bin, labeled as ``joint'' (Sec.~\ref{sec:methods:inference}). The numerical labels give the change in FoM after reconstruction in percent. Note that the vertical scales differ between panels.}
\end{figure*}

To measure how strongly the data prefer a BAO feature, we also fit a no-wiggle template to the same data~\cite{anderson_clustering_2012,seo_acoustic_2012,abbott_des_y6_bao_2024,collaboration_desi_2025-1}, with the same covariance and photo-$z$ response, and compute
\begin{equation}
\Delta\chi^2_{\rm BAO} = \chi^2_{\rm smooth} - \chi^2_{\rm BAO},
\label{eq:detection_proxy}
\end{equation}
where $\chi^2_{\rm smooth}$ and $\chi^2_{\rm BAO}$ are the minimum $\chi^2$ of the no-wiggle and BAO fits. Larger values indicate a stronger preference for the BAO feature, and we compare them across the $\sigma_0$ classes in Sec.~\ref{sec:results:cf}.


\section{Results}
\label{sec:results}

We first examine how the BAO feature in the correlation function responds to redshift errors (Sec.~\ref{sec:results:cf}), then quantify the reconstruction gain across redshift bins and $\sigma_0$ classes (Sec.~\ref{sec:results:recon}) and test whether raising the density of the sparse samples restores it (Sec.~\ref{sec:results:matched}). We then ask whether the most precise class can supply a better displacement field for the less precise ones (Sec.~\ref{sec:results:cross}), and finally combine the $\sigma_0$ classes in each redshift bin into distance constraints (Sec.~\ref{sec:results:combined}).

\subsection{BAO feature detection}
\label{sec:results:cf}

Figure~\ref{fig:cf} compares the mean monopole of the LRG1 bin before and after reconstruction for each $\sigma_0$ class. Without redshift errors, the monopole shows a prominent BAO peak that is broadened by nonlinear motions. Applying reconstruction sharpens that peak, as expected for a dense spectroscopic sample~\cite{eisenstein_improving_2007,padmanabhan_2_2012,anderson_clustering_2012,paillas_optimal_2025}. As the redshift errors grow, the radial smearing lowers the peak. At $\sigma_0 = 0.001$ and $0.003$ the peak remains clearly visible and is still sharpened by reconstruction, although the difference between the two measurements, shown in the narrow lower panels, is smaller than without redshift errors. At $\sigma_0 = 0.01$ the feature survives only as a shoulder on the declining monopole. At $\sigma_0 = 0.03$, where the pair scatter of the redshift errors exceeds the acoustic scale of about $100\Mpch$ (Table~\ref{tab:priors}), the monopole shows almost no feature, and the measurements before and after reconstruction agree within their errors.

The lower-right panel of Fig.~\ref{fig:cf} shows the corresponding constraints. The solid curves show the post-reconstruction $\Delta\chi^2$ profiles for $\aiso$, and the dot-dashed lines mark the detection statistic of Eq.~\eqref{eq:detection_proxy}, which measures how strongly the data prefer a model with BAO wiggles over one without BAO. As $\sigma_0$ increases, the $\aiso$ profile broadens and the preference for a BAO feature weakens. The $\sigma_0 = 0.001$ sample is the exception: although its redshifts are the most precise among the samples with redshift errors, its $\aiso$ profile is broader than that of the $\sigma_0 = 0.003$ sample and its BAO detection is weaker than those of the $\sigma_0 = 0.003$ and $0.01$ samples, because by construction it is much sparser (Sec.~\ref{sec:data:density}). This exception shows that the BAO detection depends on the shot noise as well as on the redshift precision. Section~\ref{sec:results:recon} below examines how the two together determine the effect of reconstruction.

\subsection{Reconstruction effects}
\label{sec:results:recon}


The gain from reconstruction depends on both the redshift precision and the number density of each sample. Tables~\ref{tab:gain} and~\ref{tab:gain_2d} list $G_{\rm 1D}$ and $G_{\rm 2D}$ from the fits to the mean data vector, with sampling errors below $3\%$, and Fig.~\ref{fig:fom_2d} shows the corresponding $\mathrm{FoM}_{\rm 2D}$. Asterisks mark the gains limited by the prior on $\aiso$ or $\aap$. The gain of $\alpha_\perp$ carries no mark, since $\alpha_\perp$ remains constrained by the data when $\aap$ reaches its prior bound.

Without redshift errors, both $G_{\rm 1D}$ and $G_{\rm 2D}$ exceed $1$ in every redshift bin, and reconstruction improves the precision on $\aiso$ by $34\%$ to $48\%$, comparable to the $31\%$ to $44\%$ found for the DESI DR1 BGS and LRG mocks at the same smoothing scale~\cite{paillas_optimal_2025}. These samples provide the reference against which we measure the effect of the redshift errors and of the density.

Looking first at the samples with $\sigma_0 = 0.001$ and $0.003$, we see that reconstruction remains effective in every sample above the density threshold, $\bar nP_0 \gtrsim 0.4$ (with $P_0$ given in Sec.~\ref{sec:methods:2pcf}). All of these samples have $G_{\rm 1D} > 1$ for $\aiso$ and $G_{\rm 2D} > 1$, and in BGS2 at $\sigma_0 = 0.001$ both gains are as large as their values without redshift errors. LRG2 at $\sigma_0 = 0.003$ is much sparser than its counterpart without redshift errors, yet it still keeps a substantial gain in both $\aiso$ and the two-dimensional constraint.

\begin{figure}[!b]
\includegraphics[width=\columnwidth]{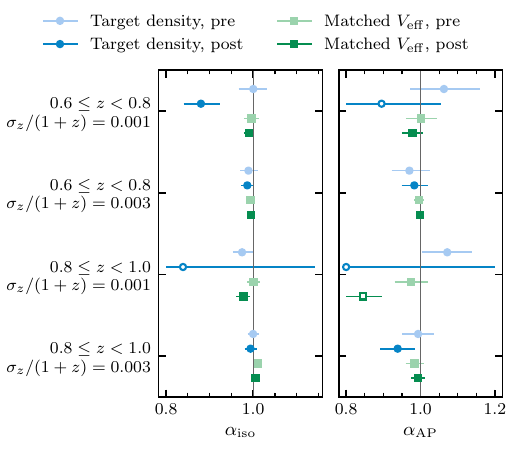}
\caption{\label{fig:robustness_density}Constraints on $\aiso$ (left) and $\aap$ (right) at $0.6 \leq z < 1.0$ for the $\sigma_0 = 0.001$ and $0.003$ samples at their target densities (blue circles) and at the densities matched to the SPHEREx effective volume (green squares), before (light) and after (dark) reconstruction, from the mean data vector. Bars are profile-likelihood intervals, and open markers flag invalid intervals. The vertical lines mark the true value.}
\end{figure}

The picture changes in the sparsest samples, even when the redshifts are precise. In LRG3 at $\sigma_0 = 0.003$, both $G_{\rm 1D}$ of $\aiso$ and $G_{\rm 2D}$ fall below $1$, and at $\sigma_0 = 0.001$ the intervals of LRG2 and LRG3 reach the prior bounds after reconstruction. The blue circles of Fig.~\ref{fig:robustness_density}, which compare the fits before (light) and after (dark) reconstruction at the target density, show what happens in LRG2 at $\sigma_0 = 0.001$: after reconstruction the $\aiso$ interval is both wider and shifted away from the true value, so at this density reconstruction degrades both the precision and the accuracy of $\aiso$. Comparing $G_{\rm 1D}$ of $\aiso$ with $\bar nP_0$ in Table~\ref{tab:gain}, we find that for $\sigma_0 \leq 0.003$, the density threshold separates samples that benefit from reconstruction from those that do not. Both $G_{\rm 2D}$ and $G_{\rm 1D}$ of $\alpha_\perp$ follow the same division. Section~\ref{sec:results:matched} tests this directly by raising the density of the sparse samples.

At larger redshift errors, the limit comes from the redshift precision instead. The samples at $\sigma_0 = 0.01$ and $0.03$ are about as dense as those without redshift errors (Table~\ref{tab:baseline_density}), yet the gain in $\aiso$ is largely lost. LRG2 at $\sigma_0 = 0.01$, which has the same density as its counterpart without redshift errors, has $G_{\rm 1D}$ of $\aiso$ and $G_{\rm 2D}$ only slightly above $1$, and in the other bins the interval of $\aiso$ or $\aap$ reaches a prior bound. In these samples the redshift errors are large enough to remove most of the radial information, and the two dilations become almost degenerate. At $\sigma_0 = 0.03$ the posterior of $\aap$ is as wide as its prior, so the width of $\aiso$ depends in part on that prior.

The data then constrain mainly the transverse dilation $\alpha_\perp = \aiso\aap^{-1/3}$, which we compute from the posterior draws of the fits to the mean data vector. At $\sigma_0 = 0.01$, $G_{\rm 1D}$ of $\alpha_\perp$ stays above $1$ in every bin, although below its value without redshift errors (Table~\ref{tab:gain}), and in the three LRG bins the fitted $\alpha_\perp$ is consistent with the true value. In LRG2, the only bin without an asterisk at this redshift error, $G_{\rm 2D}$ is close to $G_{\rm 1D}$ of $\alpha_\perp$, so the improvement of the two-dimensional constraint there comes from the transverse dilation. At $\sigma_0 = 0.03$ reconstruction changes the width of $\alpha_\perp$ by $2\%$ or less in most bins. The exceptions are LRG1, where it improves the precision by $12\%$, and BGS1, whose small volume gives the weakest BAO signal, where it widens the constraint by $16\%$.

We also verify that the post-reconstruction constraints are robust to our analysis choices. For the $\sigma_0 = 0.003$ samples after reconstruction, we change the analysis choices one at a time (see the Appendix). None of these variations shifts either dilation by more than $0.86 \sigma$, and the half-widths change by factors between $0.74$ and $1.39$.

Overall, the two limits act together. A dense sample does not recover the gain lost to large redshift errors, and precise redshifts do not recover the gain lost to shot noise. Reconstruction raises both $G_{\rm 1D}$ of $\aiso$ and $G_{\rm 2D}$ clearly above $1$ only when the sample has redshift errors of at most $\sigma_0 = 0.003$ and has $\bar nP_0 \gtrsim 0.4$. At $\sigma_0 = 0.01$ the remaining gain comes from $\alpha_\perp$.

\begin{table}[tp]
\caption{\label{tab:gain}Reconstruction gain $G_{\rm 1D}$ [Eq.~\eqref{eq:gain}] from the posterior of the mean data vector, for each redshift bin and $\sigma_0$, for $\aiso$ (upper block) and for the transverse dilation $\alpha_\perp = \aiso\aap^{-1/3}$, computed from the posterior draws (middle block), and $\bar nP_0$ of the same samples, with $P_0$ of Sec.~\ref{sec:methods:2pcf} (lower block). Asterisks in the upper block mark samples in which the profile-likelihood interval of $\aiso$ or $\aap$ reaches a prior bound before or after reconstruction, which is the case for every sample at $\sigma_0 = 0.03$. For these samples the widths, and hence the gain, are limited by the prior.}
\begin{ruledtabular}
\begin{tabular}{lccccc}
Bin & $\sigma_0 = 0$ & $0.001$ & $0.003$ & $0.01$ & $0.03$ \\
\hline
\multicolumn{6}{l}{$G_{\rm 1D}$ of $\aiso$} \\
BGS1 & 1.51 & 1.40 & 1.29 & 1.15\rlap{$^{*}$} & 0.92\rlap{$^{*}$} \\
BGS2 & 1.91 & 2.00 & 1.88 & 1.07\rlap{$^{*}$} & 0.98\rlap{$^{*}$} \\
LRG1 & 1.73 & 1.65 & 1.18 & 1.25\rlap{$^{*}$} & 1.01\rlap{$^{*}$} \\
LRG2 & 1.89 & 0.82\rlap{$^{*}$} & 1.38 & 1.08 & 1.01\rlap{$^{*}$} \\
LRG3 & 1.70 & 0.27\rlap{$^{*}$} & 0.93 & 1.09\rlap{$^{*}$} & 0.99\rlap{$^{*}$} \\
\hline
\multicolumn{6}{l}{$G_{\rm 1D}$ of $\alpha_\perp$} \\
BGS1 & 1.42 & 1.22 & 1.15 & 1.21 & 0.86 \\
BGS2 & 1.74 & 1.85 & 1.76 & 1.34 & 1.02 \\
LRG1 & 1.51 & 1.40 & 1.37 & 1.26 & 1.13 \\
LRG2 & 1.73 & 0.71 & 1.10 & 1.14 & 0.98 \\
LRG3 & 1.73 & 0.41 & 0.90 & 1.21 & 1.02 \\
\hline
\multicolumn{6}{l}{$\bar nP_0$} \\
BGS1 & 3.15 & 3.15 & 3.15 & 3.18 & 3.38 \\
BGS2 & 3.28 & 3.28 & 3.28 & 3.29 & 3.30 \\
LRG1 & 5.36 & 1.25 & 5.01 & 5.37 & 5.41 \\
LRG2 & 5.34 & 0.18 & 0.70 & 5.34 & 5.33 \\
LRG3 & 3.83 & 0.08 & 0.32 & 3.80 & 3.65 \\
\end{tabular}
\end{ruledtabular}
\end{table}

\begin{table}[tp]
\caption{\label{tab:gain_2d}Two-dimensional reconstruction gain $G_{\rm 2D}$ [Eq.~\eqref{eq:gain_2D}] from the posterior of the mean data vector, for each redshift bin and $\sigma_0$. Asterisks mark samples in which the profile-likelihood interval of $\aiso$ or $\aap$ reaches a prior bound before or after reconstruction, which is the case for every sample at $\sigma_0 = 0.03$. For these samples the widths, and hence the gain, are limited by the prior.}
\begin{ruledtabular}
\begin{tabular}{lccccc}
Bin & $\sigma_0 = 0$ & $0.001$ & $0.003$ & $0.01$ & $0.03$ \\
\hline
BGS1 & 1.95 & 1.66 & 1.65 & 1.24\rlap{$^{*}$} & 0.91\rlap{$^{*}$} \\
BGS2 & 3.64 & 3.98 & 3.29 & 1.42\rlap{$^{*}$} & 1.02\rlap{$^{*}$} \\
LRG1 & 3.00 & 2.51 & 1.45 & 1.48\rlap{$^{*}$} & 1.14\rlap{$^{*}$} \\
LRG2 & 3.49 & 0.66\rlap{$^{*}$} & 1.62 & 1.16 & 0.98\rlap{$^{*}$} \\
LRG3 & 2.82 & 0.15\rlap{$^{*}$} & 0.88 & 1.20\rlap{$^{*}$} & 1.00\rlap{$^{*}$} \\
\end{tabular}
\end{ruledtabular}
\end{table}

\subsection{Samples matched to the SPHEREx effective volume}
\label{sec:results:matched}

The comparison in Sec.~\ref{sec:results:recon} suggests that the density controls whether reconstruction helps at small redshift errors. Here we test whether raising the density of a sparse sample, at fixed redshift error and in the same bin, is enough to restore the gain. Since the mock footprint covers only a fraction of the SPHEREx area, we raise the density of the LRG2 and LRG3 samples with $\sigma_0 = 0.001$ and $0.003$ until their effective volume on the mock footprint equals the effective volume at the target densities over the full SPHEREx survey area~\cite{feder_universe_2024}. For LRG2 at $\sigma_0 = 0.003$ the required density exceeds what the mocks contain, so we use the full mock, which nearly reaches the SPHEREx effective volume. In LRG1, no density on the mock footprint reaches the SPHEREx effective volume, so these samples are not matched. The matched samples contain the galaxies of the corresponding main samples and are reconstructed, measured, and fitted in the same way, each with its own covariance.

Figure~\ref{fig:robustness_density} compares the constraints from these samples at their target (blue circles) and matched (green squares) densities, and Table~\ref{tab:matched} lists the corresponding $G_{\rm 1D}$ of $\aiso$, here computed from the profile-likelihood widths. For LRG2 at $\sigma_0 = 0.003$, the profile-likelihood gain at the target density ($1.42$) differs from the posterior gain in Table~\ref{tab:gain} ($1.38$) only through the width estimator. Raising the density restores the reconstruction gain. In LRG2 at $\sigma_0 = 0.001$, where reconstruction degrades the constraint at the target density, the matched sample gains as much as the dense samples of Sec.~\ref{sec:results:recon}, and LRG3 at $\sigma_0 = 0.003$ moves from no gain to a clear improvement. LRG3 at $\sigma_0 = 0.001$ is consistent with this picture: even at the matched effective volume its density remains low, and its gain stays below $1$. LRG2 at $\sigma_0 = 0.003$, which already lies above the density threshold, gains only slightly more at the higher density. Together with the main samples, the matched samples place the density threshold between $\bar nP_0 = 0.32$ and $0.45$.

\begin{table}[tp]
\caption{\label{tab:matched}Values of $\bar nP_0$ and reconstruction gain of the samples at their target density and at the density matched to the SPHEREx effective volume. The gain is the ratio of the pre- to post-reconstruction widths of the profile-likelihood intervals of $\aiso$, from the mean data vector. The asterisk marks an $\aiso$ gain limited by the prior. For LRG2 at $\sigma_0 = 0.003$ the required density exceeds that of the mock, so the matched sample is the full mock, which reaches $98\%$ of the SPHEREx effective volume.}
\begin{ruledtabular}
\begin{tabular}{lcccc}
 & \multicolumn{2}{c}{$\bar n P_0$} & \multicolumn{2}{c}{$G_{\rm 1D}$} \\
Sample & Target & Matched & Target & Matched \\
\hline
LRG2, $\sigma_0 = 0.001$ & 0.18 & 0.45 & 0.78 & 1.62 \\
LRG2, $\sigma_0 = 0.003$ & 0.70 & 5.34 & 1.42 & 1.53 \\
LRG3, $\sigma_0 = 0.001$ & 0.08 & 0.18 & 0.14\rlap{$^{*}$} & 0.91 \\
LRG3, $\sigma_0 = 0.003$ & 0.32 & 0.98 & 0.94 & 1.34 \\
\end{tabular}
\end{ruledtabular}
\end{table}

\subsection{Cross-\texorpdfstring{$\sigz$}{sigma\_z} sample reconstruction}
\label{sec:results:cross}

So far, each $\sigma_0$ class has been reconstructed with its own displacement field. In a survey with several quality bins, however, the displacement field can also be estimated from another sample~\cite{cohn_combining_2016,modi_mind_2021,valcin_combined_2025,sanders_unified_2026}. The most precise class retains the most radial information~\cite{seo_probing_2003,blake_bridle_2005,ross_optimized_2017,mataroman_forecast_2025}, which raises the question of whether its displacement field can improve the reconstruction of the less precise classes. We test this with the partitioned samples of Sec.~\ref{sec:data:partition}, using the $\sigma_0 = 0.003$ class as the source and the $\sigma_0 = 0.01$ and $0.03$ classes as targets.

\begin{figure*}[!tp]
\includegraphics[width=\textwidth]{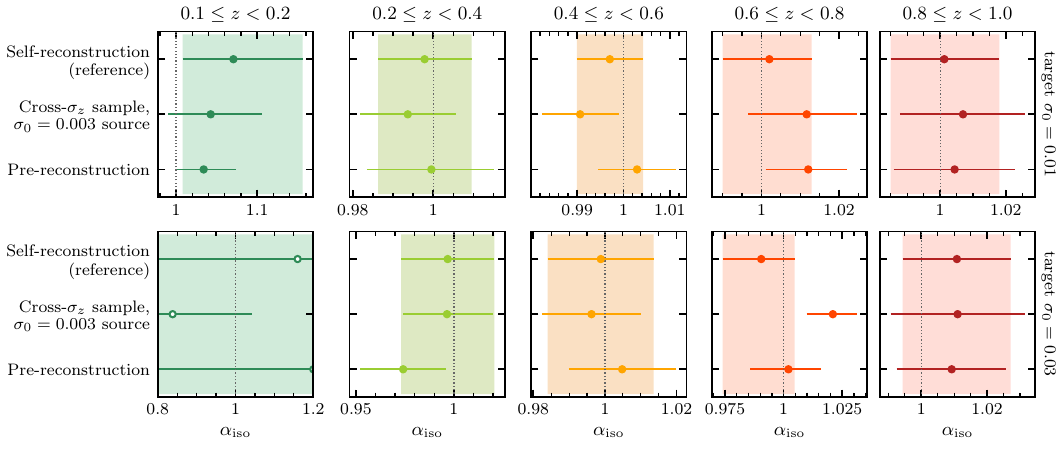}
\caption{\label{fig:cross_sample}Isotropic dilation $\aiso$, fitted with $\aap$ fixed at $1$, from the mean data vector for the $\sigma_0 = 0.01$ (upper row) and $0.03$ (lower row) target classes of the partitioned samples, in each redshift bin (columns) at $\Sigma_{\rm sm} = 25\Mpch$: self-reconstruction (top entry and shaded band), cross-$\sigz$ sample reconstruction from the $\sigma_0 = 0.003$ class, and the pre-reconstruction fit. Bars are profile-likelihood intervals, and open markers flag invalid intervals. Dotted lines mark the true value, and the horizontal range differs between panels.}
\end{figure*}

Figure~\ref{fig:cross_sample} compares $\aiso$ from self-reconstruction, cross-$\sigz$ sample reconstruction, and the pre-reconstruction fit. Because $\aap$ reaches a prior bound for these targets and truncates the $\aiso$ interval, we fit $\aiso$ alone in this comparison, with $\aap$ fixed at its true value of $1$. For the $\sigma_0 = 0.01$ targets (upper row), cross-$\sigz$ sample reconstruction widens the $\aiso$ interval relative to self-reconstruction by $15\%$ to $22\%$ in the three LRG bins, so that it is wider than the pre-reconstruction interval. In BGS2 the two reconstructions narrow the interval by about a quarter and agree to within $3\%$. For the $\sigma_0 = 0.03$ targets (lower row), self-reconstruction changes the interval by at most $9\%$ relative to the pre-reconstruction fit, and cross-$\sigz$ sample reconstruction changes it in either direction, from $31\%$ narrower in LRG2 to $24\%$ wider in LRG3.

Table~\ref{tab:cross} makes the same comparison for the transverse dilation in the fits with $\aap$ free. For the $\sigma_0 = 0.01$ targets, cross-$\sigz$ sample reconstruction widens the $\alpha_\perp$ posterior relative to self-reconstruction by $11\%$ to $37\%$ in the three LRG bins, beyond even the pre-reconstruction width in LRG2, and the widening persists at $\Sigma_{\rm sm} = 15\Mpch$. In BGS2 the two widths nearly agree. For the $\sigma_0 = 0.03$ targets the ratios lie on both sides of $1$, and in LRG2, where the ratio is lowest, the best fits scatter more across realizations with cross-$\sigz$ sample reconstruction than with self-reconstruction. In the LRG bins the source lies at or below the density threshold.

\begin{table}[tp]
\caption{\label{tab:cross}Width of the $\alpha_\perp$ posterior with cross-$\sigz$ sample reconstruction relative to self-reconstruction, for the $\sigma_0 = 0.01$ and $0.03$ targets, from the mean data vector at $\Sigma_{\rm sm} = 25\Mpch$. Values above $1$ mean a wider posterior with cross-$\sigz$ sample reconstruction. The second column gives $\bar n P_0$ of the $\sigma_0 = 0.003$ source class. BGS1 is omitted because its small volume leaves the BAO feature too weak for a comparison.}
\begin{ruledtabular}
\begin{tabular}{lccc}
Bin & Source $\bar n P_0$ & $\sigma_0 = 0.01$ & $\sigma_0 = 0.03$ \\
\hline
BGS2 & 0.64 & 1.04 & 0.97 \\
LRG1 & 0.38 & 1.14 & 0.92 \\
LRG2 & 0.10 & 1.37 & 0.66 \\
LRG3 & 0.05 & 1.11 & 1.24 \\
\end{tabular}
\end{ruledtabular}
\end{table}

\subsection{Combined constraints}
\label{sec:results:combined}

Finally, we combine the $\sigma_0 > 0$ classes of the main samples in each redshift bin (Sec.~\ref{sec:methods:inference}). Without the prior-limited classes, the combination keeps the $\sigma_0 = 0.001$ and $0.003$ classes in BGS1, BGS2, and LRG1, the $\sigma_0 = 0.003$ and $0.01$ classes in LRG2, and only the $\sigma_0 = 0.003$ class in LRG3. Figure~\ref{fig:fom_2d} shows that reconstruction raises $\mathrm{FoM}_{\rm 2D}$ of the combination in the four bins below $z = 0.8$, by $65\%$, $297\%$, $59\%$, and $43\%$ from BGS1 to LRG2, and lowers it by $12\%$ in LRG3. In a bootstrap over the 25 realizations, the $68\%$ interval of $G_{\rm 2D}$ lies above $1$ in these four bins, and the $95\%$ interval lies above $1$ in BGS1, BGS2, and LRG1.

\begin{figure*}
\includegraphics[width=\textwidth]{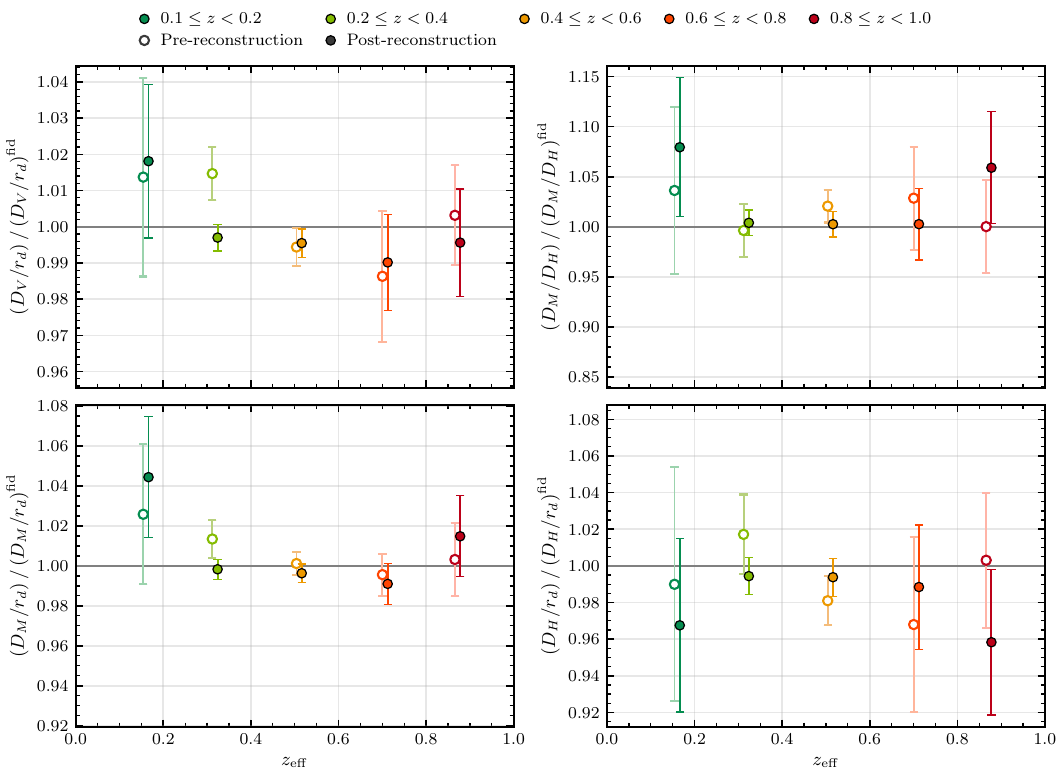}
\caption{\label{fig:distance_ratios}Distance ratios $D_V/r_d$, $D_M/D_H$, $D_M/r_d$, and $D_H/r_d$ relative to the fiducial cosmology of Table~\ref{tab:cosmo}, as a function of effective redshift, from the combination of the $\sigma_0 > 0$ classes that are not prior-limited in each redshift bin (Sec.~\ref{sec:methods:inference}), fitted to the mean data vector, before (open) and after (filled) reconstruction. The ratios follow from $\aiso$ and $\aap$ through the relations of Sec.~\ref{sec:methods:template}, with $D_M/D_H = 1/\aap$, and the error bars propagate the covariance of the two dilations to first order. The effective redshift is the mean over the combined classes, and the pre- and post-reconstruction points are offset slightly for visibility.}
\end{figure*}

Figure~\ref{fig:distance_ratios} expresses the combined constraints as distance ratios relative to the fiducial cosmology, using fits to the mean data vector. After reconstruction, the distance ratios are consistent with the true values in every bin, within $1.5\sigma$. Reconstruction tightens $D_V/r_d$ in the four bins below $z = 0.8$, by $50\%$ in the most favorable case. In LRG3, where only the $\sigma_0 = 0.003$ class enters, it widens all four distance ratios, $D_V/r_d$ by $7\%$.

\begin{figure*}[!tp]
\includegraphics[width=\textwidth]{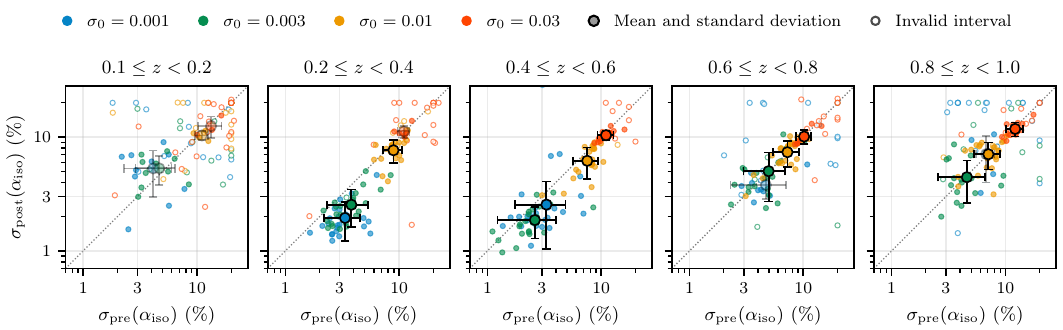}
\caption{\label{fig:recon_quality}Precision of $\aiso$ in individual realizations before and after reconstruction. Each small marker is one of the 25 realizations of a $\sigma_0$ class, placed at the half-widths of its profile-likelihood intervals before and after reconstruction. Realizations below the dotted line are tightened by reconstruction. Large markers show the mean and standard deviation of each class and are drawn transparent where fewer than 13 of the 25 realizations of that class have valid intervals before and after reconstruction. Open markers flag invalid intervals, which do not enter the mean.}
\end{figure*}

Figure~\ref{fig:recon_quality} shows the same comparison for individual realizations, each of which covers about a quarter of the SPHEREx area. In BGS2 and LRG1, where the BAO signal is strongest, reconstruction tightens $\aiso$ in 89 of the 98 realizations with valid intervals in the $\sigma_0 = 0.001$ and $0.003$ classes, and in 37 of 43 at $\sigma_0 = 0.01$, where the $\aiso$ interval also reflects the $\aap$ prior. The scatter of the best fits shows the same improvement. In BGS2 and LRG1 at $\sigma_0 \leq 0.003$, the scatter of the 25 best-fit values of $\aiso$ shrinks by factors of $1.2$ to $2.1$ after reconstruction. In BGS1, LRG2, and LRG3 the realizations scatter about the line of equal precision with no systematic gain, since the BAO feature is detected only weakly in a single realization of these samples. There the gains of Sec.~\ref{sec:results:recon} appear with the larger volume of the mean data vector. In BGS1 at every $\sigma_0$, in BGS2 at $\sigma_0 = 0.03$, and in LRG2 and LRG3 at $\sigma_0 = 0.001$, fewer than 13 of the 25 realizations have valid intervals before and after reconstruction, mostly because the other intervals reach a prior bound on $\aiso$. Figure~\ref{fig:recon_quality} draws the means of these classes faintly.

\section{Discussion}
\label{sec:discussion}

Our results separate two limits on reconstruction with photometric redshifts, one set by the redshift error and one by the shot noise of the sample. In this section we interpret each limit and assess their implications for SPHEREx along with the main caveats of our setup.

The first limit is the redshift error itself. In samples above the density threshold of Sec.~\ref{sec:results:recon}, reconstruction keeps much of its gain in $\aiso$ up to $\sigma_0 = 0.003$, loses most of it by $\sigma_0 = 0.01$, and leaves the width of $\aiso$ almost unchanged at $\sigma_0 = 0.03$. Equation~\eqref{eq:radial_total} shows why. Reconstruction can only reduce the nonlinear damping $\Sigma_\parallel$, while the photo-$z$ term $2\sigma_r^2$ is unchanged (Sec.~\ref{sec:methods:photoz}). At $\sigma_0 = 0.003$ the pair scatter $\sqrt2\sigma_r$ is less than twice the nonlinear radial damping (Table~\ref{tab:priors}), so reducing $\Sigma_\parallel$ still sharpens the radial BAO feature. This is also the redshift precision that Ref.~\cite{benitez_pau_2009} found sufficient to measure the BAO feature in the radial direction. At $\sigma_0 = 0.01$ the pair scatter is several times larger, and at $\sigma_0 = 0.03$ an order of magnitude larger, so the photo-$z$ term dominates the total radial damping and even a perfect displacement field would leave the radial BAO feature almost as degraded as before. The displacement estimate degrades as well. At $\sigma_0 = 0.003$, the radial scatter per galaxy is smaller than $\Sigma_{\rm sm}$, whereas at larger $\sigma_0$ it exceeds the smoothing scale [Eq.~\eqref{eq:photoz_radial}], so the displacement field estimated from the smeared density loses its radial structure~\cite{chan_reconstructing_2024}. Reconstruction is therefore left to sharpen only the transverse BAO signal, and even this improvement is reduced because the displacement field is estimated less accurately~\cite{chan_reconstructing_2024,ding_effect_2026} (Sec.~\ref{sec:results:recon}).

The second limit is shot noise in the displacement estimate, which removes the gain in the sparser samples even when the redshifts are precise (Sec.~\ref{sec:results:recon}). The matched samples show that this limit is set by the density itself, since raising the density at fixed redshift error and in the same bin restores the gain (Sec.~\ref{sec:results:matched}). This agrees qualitatively with Refs.~\cite{white_shot_2010,seo_modeling_2016}, where the gain from reconstruction saturates for dense tracers and declines as the shot noise grows. Our threshold marks the density below which no improvement remains, at the end of a gradual decline~\cite{fontribera_desi_2014,desicollaboration_desi_2016,seo_modeling_2016}. The value of the threshold depends on the tracer, the bias, the smoothing scale, and the scale at which the galaxy power is evaluated~\cite{white_shot_2010,seo_modeling_2016,vargasmagana_clustering_2017,fontribera_desi_2014}, but its existence means that the density of a sample, as well as its redshift precision, determines whether reconstruction improves the BAO constraints. Reference~\cite{chan_reconstructing_2024} likewise found gains for dense matter samples, while the number density of their halo samples was too low to show the effect of reconstruction. Taken together, these results show that the benefit of standard three-dimensional reconstruction in a photometric survey comes from the classes that combine precise redshifts with a relatively high density. 

The same two limits also explain why the displacement field of the $\sigma_0 = 0.003$ class gives no consistent gain for the less precise classes of the partitioned samples (Sec.~\ref{sec:results:cross}). First, each target galaxy keeps its own radial scatter after the shift, however precise the redshifts of the source are, so by Eq.~\eqref{eq:radial_total} reconstruction can at best sharpen the transverse BAO signal. Indeed, self-reconstruction of the same targets narrows $\alpha_\perp$ by up to $28\%$ at $\sigma_0 = 0.01$, in BGS2, and changes it by $9\%$ or less at $\sigma_0 = 0.03$. Second, in the three LRG bins the source lies at or below the density threshold of Sec.~\ref{sec:results:recon}, so shot noise in its displacement field outweighs its more precise redshifts. Even the denser source of BGS2, which lies above the threshold, only matches self-reconstruction. Since the partitioned classes are much sparser than the SPHEREx forecast (Sec.~\ref{sec:data:partition}), a test with a source at the full SPHEREx density is needed to determine whether a higher-precision class can supply a better displacement field.

\begin{figure}[!tb]
\includegraphics[width=\columnwidth]{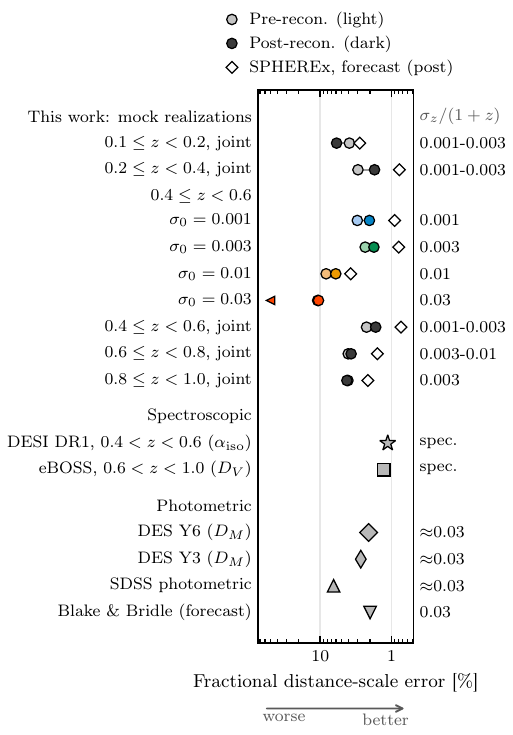}
\caption{\label{fig:literature_comparison}Fractional precision on the BAO distance scale from this work compared with published measurements: DESI DR1~\cite{collaboration_desi_2025-1}, eBOSS LRGs~\cite{bautista_eboss_lrg_2021}, DES Y3 and Y6~\cite{abbott_des_y3_bao_2022,abbott_des_y6_bao_2024}, SDSS photometric LRGs~\cite{padmanabhan_clustering_2007}, and the forecast of Ref.~\cite{blake_bridle_2005}. Circles show the median profile-likelihood half-width of $\aiso$ across valid mock realizations, before (light) and after (dark) reconstruction, for each $\sigma_0 > 0$ class in LRG1 and for the combination of the classes that are not prior-limited in each bin (``joint'', Table~\ref{tab:precision}). Diamonds show post-reconstruction forecasts for a $30{,}000\,{\rm deg}^2$ SPHEREx survey. Open diamonds use Fisher forecasts at the target densities. For the joint rows, the forecast combines the $\sigma_0 = 0.003$, $0.01$, and $0.03$ classes as disjoint SPHEREx samples. Forecasts exceeding $50\%$ are plotted as triangles at the axis edge, and the right-hand column lists the redshift precision used in that row.}
\end{figure}

\begin{table}[tp]
\caption{\label{tab:precision}Precision of $\aiso$ in a single realization, before and after reconstruction, for each $\sigma_0$ class in LRG1 and for the combination of the $\sigma_0 > 0$ classes in each redshift bin (Sec.~\ref{sec:methods:inference}). Here $\sigma(\aiso)$ is the median, over the realizations with valid intervals, of the half-width of the profile-likelihood interval, and $N_{\rm valid}$ is the number of those realizations out of 25. For a combination, $\sigma(\aiso)$ combines the medians of the classes that enter the combination (Sec.~\ref{sec:methods:inference}), and the listed $N_{\rm valid}$ is the smallest number among the classes that enter with nonzero weight. The last column gives the forecast after reconstruction for a $30{,}000\,{\rm deg}^2$ SPHEREx survey (Sec.~\ref{sec:discussion}). For a combination, the forecast treats the $\sigma_0 = 0.003$, $0.01$, and $0.03$ classes as disjoint samples at their SPHEREx target densities. The $\sigma_0 = 0$ class has no SPHEREx forecast.}
\begin{ruledtabular}
\begin{tabular}{lccccc}
 & \multicolumn{2}{c}{$\sigma(\aiso)$ (\%)} & \multicolumn{2}{c}{$N_{\rm valid}$} & $\sigma_\text{SPHEREx}(\aiso)$ \\
Sample & Pre & Post & Pre & Post & (\%) \\
\hline
LRG1, $\sigma_0 = 0$ & 1.86 & 1.05 & 24 & 24 & --- \\
LRG1, $\sigma_0 = 0.001$ & 3.02 & 2.04 & 25 & 24 & 0.90 \\
LRG1, $\sigma_0 = 0.003$ & 2.34 & 1.77 & 25 & 25 & 0.79 \\
LRG1, $\sigma_0 = 0.01$ & 8.28 & 6.06 & 24 & 25 & 3.74 \\
LRG1, $\sigma_0 = 0.03$ & 10.90 & 10.60 & 20 & 19 & ---\footnotemark[1] \\
\hline
BGS1, combined & 3.91 & 5.91 & 11 & 14 & 2.80 \\
BGS2, combined & 2.96 & 1.73 & 24 & 25 & 0.78 \\
LRG1, combined & 2.24 & 1.67 & 25 & 24 & 0.74 \\
LRG2, combined & 4.05 & 3.69 & 22 & 20 & 1.58 \\
LRG3, combined & 4.09 & 4.23 & 19 & 17 & 2.15 \\
\end{tabular}
\end{ruledtabular}
\footnotetext[1]{The forecast width exceeds the prior range of $\aiso$, so this class alone does not constrain the BAO scale. The widths measured for this class in the mocks are limited by the prior on $\aap$.}
\end{table}

We now turn from the gains to the absolute precision. Figure~\ref{fig:literature_comparison} compares our mock constraints with published BAO measurements and post-reconstruction forecasts for a full SPHEREx-volume survey, with the corresponding values listed in Table~\ref{tab:precision}. After reconstruction, a single realization of the combined classes reaches $1.7\%$ in BGS2 and LRG1, comparable to the photometric measurements of the Dark Energy Survey~\cite{abbott_des_y3_bao_2022,abbott_des_y6_bao_2024}, while LRG2, LRG3, and BGS1 are less precise. Each class enters through the median over its realizations with valid intervals. In BGS1, only 11 and 14 of the 25 realizations have valid intervals before and after reconstruction.

The SPHEREx forecasts use the Fisher matrix of our likelihood~\cite{tegmark_karhunen-loeve_1997,heavens_statistical_2010}, $F = J^{\mathsf T}C_{\rm G}^{-1}J + F_{\rm prior}$. Here $J$ contains the derivatives of the windowed model multipoles with respect to all varied parameters at $\aiso = \aap = 1$ and $b_1 = b_{\rm rec}$, $F_{\rm prior}$ is the curvature of the Gaussian priors of Table~\ref{tab:priors}, and $C_{\rm G}$ is the Gaussian covariance of the multipoles~\cite{grieb_gaussian_2016}. The forecast is computed with the photo-$z$ response and Poisson noise and projected through the measured $RR$ window. We compute Fisher forecasts only for the post-reconstruction constraints. For a SPHEREx-like sample we evaluate the noise and the transverse post-reconstruction damping of Eq.~\eqref{eq:transverse_center} at its target density, keep $\Sigma_\parallel$ and $\Sigma_s$ at the centers of their priors, and divide $C_{\rm G}$ by the ratio of the SPHEREx area to the mock area. The window and the effective redshift are those of the mocks. The larger sky area of SPHEREx improves the post-reconstruction precision in every bin, reaching subpercent constraints in BGS2 and LRG1.

We also forecast the combination of the $\sigma_0 = 0.003$, $0.01$, and $0.03$ classes, which corresponds to a SPHEREx analysis of samples 1, 2, and 3 together~\cite{heinrich_measuring_2024}. Since SPHEREx assigns each galaxy to a single sample, we treat the three classes as disjoint samples of the same volume, each with the model, priors, and covariance of its single-class forecast. We stack the auto-correlation multipoles of the three classes into one data vector, in which the classes share $\aiso$ and $\aap$ but keep their own bias, broadband, and damping parameters. The covariance between two classes has no shot-noise term, since the classes share no galaxies, and contains only the sample variance of the density field that both classes trace, computed from their cross power spectrum. Leaving out the cross-correlations between classes makes the combined forecast conservative, since they can only add information.

How much the combination adds depends on how sparse the $\sigma_0 = 0.003$ class is. At its SPHEREx density this class has $\bar nP_0 \approx 70$, $30$, $5$, $0.7$, and $0.3$ from BGS1 to LRG3. In BGS1 and BGS2 its errors are dominated by sample variance, which the other classes share, so the combination raises $\mathrm{FoM}_{\rm 2D}$ by less than $2\%$ over the $\sigma_0 = 0.003$ class alone, compared with $40\%$ to $50\%$ if the classes were independent. In LRG1 the gain is $23\%$. In LRG2 and LRG3, the $\sigma_0 = 0.01$ class is about 13 times denser than the $\sigma_0 = 0.003$ class and measures the transverse BAO signal with less shot noise. The combination therefore narrows the forecast of $\alpha_\perp$ to a third and a sixth, respectively, of that of the $\sigma_0 = 0.003$ class and raises $\mathrm{FoM}_{\rm 2D}$ about threefold over the best single class. These two gains are the least certain, because in LRG2 and LRG3 the single-class forecast of the $\sigma_0 = 0.003$ class is wider than the width measured in the matched samples (Sec.~\ref{sec:results:matched}).

The two limits also translate into practical guidance for SPHEREx. In each redshift bin, reconstruction should be applied to the classes with $\sigma_0 \leq 0.003$ wherever their density lies above the threshold, while the less precise classes contribute mainly through the transverse dilation. At the forecast densities, the $\sigma_0 = 0.003$ class satisfies this condition below $z = 0.8$ but not above, where it lies below the density threshold (Table~\ref{tab:gain}). At $0.8 \leq z < 1.0$, reconstruction with $\Sigma_{\rm sm} = 15\Mpch$ is not expected to improve the $\sigma_0 = 0.003$ class unless its number density or bias exceeds the values used here. A larger smoothing scale recovers only a small part of the gain, as it does for sparse spectroscopic tracers~\cite{white_shot_2010,seo_modeling_2016,paillas_optimal_2025}. For LRG3 at $\sigma_0 = 0.003$, reconstruction degrades the precision on $\aiso$ by $7\%$ at $15\Mpch$, leaves it unchanged at $25\Mpch$, and improves it by $7\%$ at $35\Mpch$ (see the Appendix).

Several differences between our mock samples and real SPHEREx observations limit the direct applicability of these results. The first is volume. A single realization covers about a quarter of the SPHEREx area, so the absolute precision of our mocks is pessimistic for SPHEREx, whereas the reconstruction gains, which depend on the density rather than the area, transfer more directly~\cite{seo_improved_2007,fontribera_desi_2014}. The gains and the density threshold, however, come from fits to the mean of the 25 realizations, whose covariance corresponds to about six times the SPHEREx area, and a single realization is too noisy to show the threshold (Sec.~\ref{sec:results:combined}).

The second is density. Where the SPHEREx targets exceed what the mocks can provide, namely, in all BGS samples and in the LRG samples at $\sigma_0 = 0.01$ and $0.03$, our samples have a lower density than the target (Sec.~\ref{sec:data:density}). Real SPHEREx samples at these redshift errors are denser, but since our samples already lie above the density threshold, the higher density should mainly improve the absolute precision rather than the gain, which at $\sigma_0 \geq 0.01$ is limited by the redshift error. The density matters most for cross-$\sigz$ sample reconstruction, where a source at the SPHEREx density could behave differently.

The third is selection. Our galaxies are DESI LRG and BGS samples with a spectroscopic selection on the DESI DR1 footprint, whereas SPHEREx selects galaxies by the quality of their spectrophotometric redshifts over most of the sky, and their bias will differ~\cite{dore_cosmology_2015,heinrich_measuring_2024,feder_universe_2024}. Since we express the threshold through a fixed $P_0$ chosen for the DESI tracers, it should be expressed in terms of the clustering power of the SPHEREx galaxies themselves. For the most precise SPHEREx sample at $0.6 \leq z < 1.0$, where the threshold matters, the forecast biases of $2.3$ and $2.1$~\cite{spherex_public_products_v28} exceed the $b_{\rm rec} = 2.0$ used here, so the threshold would be reached at a somewhat lower density.

Finally, our redshift errors are Gaussian with the amplitude of the upper edge of each SPHEREx quality bin. Most galaxies in a real bin have smaller estimated errors~\cite{dore_cosmology_2015,feder_universe_2024,heinrich_measuring_2024}, which makes our results conservative in this respect, but a real catalog also contains catastrophic failures and asymmetric tails, which would impact the observed correlation function~\cite{chan_general_photoz_2022,feder_universe_2024,pullen_interloper_2016,massara_line_2021,ding_effect_2026} and thus the BAO constraints.

\section{Conclusion}
\label{sec:conclusion}

We have evaluated the performance of standard density-field reconstruction on DESI \abacus\summit\ mocks with Gaussian redshift errors from $\sigma_0 \equiv \sigz/(1+z) = 0.001$ to $0.03$ and SPHEREx-motivated number densities. Our main findings are as follows:
\begin{enumerate}
\item Reconstruction remains effective for redshift errors up to $\sigma_0 = 0.003$. Without redshift errors, it improves the precision on $\aiso$ by $34\%$ to $48\%$ and raises $\mathrm{FoM}_{\rm 2D}$ by $95\%$ to $264\%$. Samples with $\sigma_0 \leq 0.003$ and $\bar nP_0 \gtrsim 0.4$ retain improvements of $15\%$ to $50\%$ in the precision on $\aiso$.
\item At $\sigma_0 \geq 0.01$, the data constrain mainly the transverse dilation $\alpha_\perp$. For $\sigma_0 = 0.01$ in the LRG bins ($0.4 \leq z < 1.0$), reconstruction improves the precision on $\alpha_\perp$ by $12\%$ to $21\%$, compared with $34\%$ to $42\%$ without redshift errors.
\item Number density sets a second limit, even for precise redshifts. In fits to the mean data vector for $\sigma_0 \leq 0.003$, reconstruction reduces the width of $\aiso$ in every sample with $\bar nP_0 \geq 0.45$ and in none with $\bar nP_0 \leq 0.32$. Raising the density of LRG2 at $\sigma_0 = 0.001$ and LRG3 at $\sigma_0 = 0.003$ by factors of $2.5$ and $3.1$, to match the SPHEREx effective volume, restores improvements of $38\%$ and $25\%$ in the precision on $\aiso$.
\item Estimating the displacement field from the $\sigma_0 = 0.003$ class of the partitioned samples yields no consistent improvement over self-reconstruction for the less precise classes. The redshift errors of the targets confine any potential gain to the transverse direction, and the source ($\bar nP_0 = 0.05$ to $0.38$ at $z \geq 0.4$) is too sparse to provide it.
\end{enumerate}

Our results indicate that standard reconstruction should improve BAO constraints in samples with $\sigma_0 \leq 0.003$ wherever $\bar nP_0 \gtrsim 0.4$, while less precise samples are best analyzed through the transverse dilation. Natural extensions of this work include mocks with the SPHEREx target selection and redshift distribution, realistic photo-$z$ error models with catastrophic failures, and cross-$\sigz$ sample reconstruction using a displacement source at the full SPHEREx density.

\begin{acknowledgments}
We acknowledge support from the SPHEREx project under a grant from the NASA Goddard Space Flight Center to the California Institute of Technology and subsequently to the University of Arizona for SPHEREx L4 cosmology R\&D. This work was in part supported by NASA Roman WFS 22-ROMAN22-0016, which funds the ``CosmoSchool'' undergraduate research program at the University of Arizona. Computations in this work were performed using High Performance Computing (HPC) resources supported by the University of Arizona TRIF, UITS, and Research, Innovation, and Impact (RII) and maintained by the UArizona Research Technologies department.
This research used data obtained with the Dark Energy Spectroscopic Instrument (DESI). DESI construction and operations is managed by the Lawrence Berkeley National Laboratory. This material is based upon work supported by the U.S. Department of Energy, Office of Science, Office of High-Energy Physics, under Contract No. DE-AC02-05CH11231, and by the National Energy Research Scientific Computing Center, a DOE Office of Science User Facility under the same contract. Additional support for DESI was provided by the U.S. National Science Foundation (NSF), Division of Astronomical Sciences under Contract No. AST-0950945 to the NSF’s National Optical-Infrared Astronomy Research Laboratory; the Science and Technology Facilities Council of the United Kingdom; the Gordon and Betty Moore Foundation; the Heising-Simons Foundation; the French Alternative Energies and Atomic Energy Commission (CEA); the National Council of Humanities, Science and Technology of Mexico (CONAHCYT); the Ministry of Science and Innovation of Spain (MICINN), and by the DESI Member Institutions: \url{https://www.desi.lbl.gov/collaborating-institutions}. The DESI collaboration is honored to be permitted to conduct scientific research on I’oligam Du’ag (Kitt Peak), a mountain with particular significance to the Tohono O’odham Nation. Any opinions, findings, and conclusions or recommendations expressed in this material are those of the author(s) and do not necessarily reflect the views of the U.S. National Science Foundation, the U.S. Department of Energy, or any of the listed funding agencies.
T.W. thanks Spencer Everett, Richard Feder, and Joe Adamo for useful discussions.
\end{acknowledgments}

\section*{Data Availability}
The code used in this work and the data behind the figures and tables are openly available~\cite{wu_photoz_bao_code_2026}. Because of their size, the measured correlation functions, covariance matrices, and posterior samples are available from the authors upon reasonable request. The DESI DR1 \abacus\summit\ mocks are public~\cite{desi_dr1_mocks_2025,desi_dr1_release_2025,adame_desi_2025-1}, and the SPHEREx forecast densities come from version 28 of the public SPHEREx products~\cite{spherex_public_products_v28}.

\section*{AI Use Disclosure}
AI tools assisted with literature search, with writing code for the analysis and the figures, and with drafting and proofreading parts of the text. The tools used were ChatGPT with Codex (GPT-6.1 Sol, GPT-6 Astra, GPT-6.1 Astra, GPT-6.2 Astra) and Claude (Opus 4.6, 4.7, 4.8, 5, and 5.5, Sonnet 4.6 and 5, and Fable 5.1 and 5.2). T.W. directed each task and reviewed its output. The analysis code is covered by the test suite of the public repository, and the numbers in the paper were verified from saved products and checked by the authors. Responsibility for the final manuscript lies entirely with the authors.

\appendix*

\section{Robustness tests}
\label{app:sensitivity}

We test the choices of the reference analysis by changing them one at a time, for $\sigma_0 = 0.003$ in all five redshift bins after reconstruction. The reference is the fit of Sec.~\ref{sec:methods:fitting} with the broadband of Eq.~\eqref{eq:broadband}, \recsym\ reconstruction at $\Sigma_{\rm sm} = 15\Mpch$, and both caps combined. The variants are (i) the pre-reconstruction measurement; (ii) flat priors on the damping scales, uniform in $[0,20]\Mpch$ for $\Sigma_\perp$ and $\Sigma_s$ and in ${[0,(20^2+2\sigma_r^2)^{1/2}]}\Mpch$ for $\Sigma_\parallel$, where the upper edge includes the pair scatter of the redshift errors; (iii) the piecewise cubic spline broadband of Ref.~\cite{chen_baryon_2024}, with two spline terms in the quadrupole (PCS2), in place of Eq.~\eqref{eq:broadband}; (iv) the RecIso convention, in which the galaxies are shifted by the full displacement and the randoms by $-\bm\Psi$ only, fitted with the Kaiser factor $b_1 + f\mu^2[1 - S(k)]$; and (v) a smoothing scale of $25\Mpch$. The photo-$z$ response is the same in all variants. Variants (ii) and (iii) refit the reference measurements, while (iv) and (v) have their own measurements and covariances.

\begin{figure*}[tb]
\includegraphics[width=\textwidth]{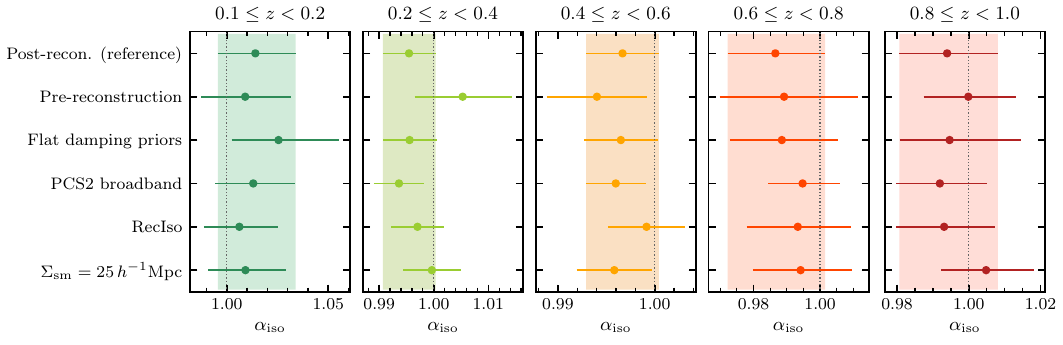}
\caption{\label{fig:robustness_choices_iso}Isotropic dilation $\aiso$ at $\sigma_0 = 0.003$ from the mean data vector, in each redshift bin (panels): the post-reconstruction reference analysis (top entry and shaded band) and the variants of the Appendix beneath it. Bars are profile-likelihood intervals. Open markers flag invalid intervals. Dotted lines mark the true value, and the horizontal range differs between panels.}
\end{figure*}

\begin{figure*}[tb]
\includegraphics[width=\textwidth]{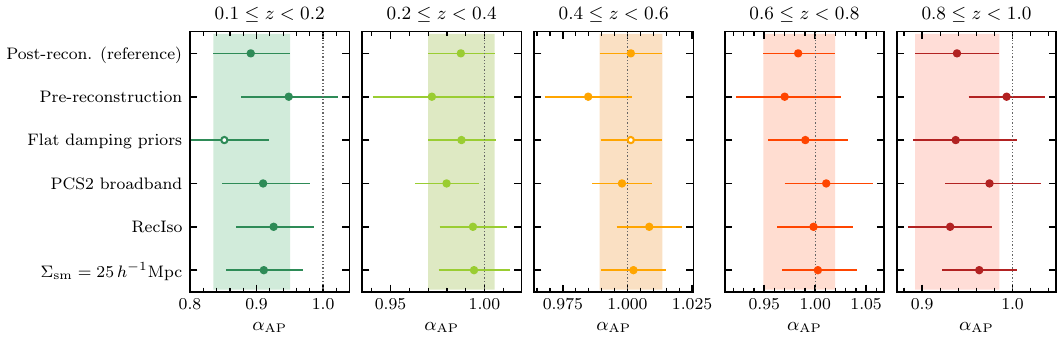}
\caption{\label{fig:robustness_choices_ap}Same as Fig.~\ref{fig:robustness_choices_iso}, for $\aap$.}
\end{figure*}

\begin{figure*}[tb]
\includegraphics[width=\textwidth]{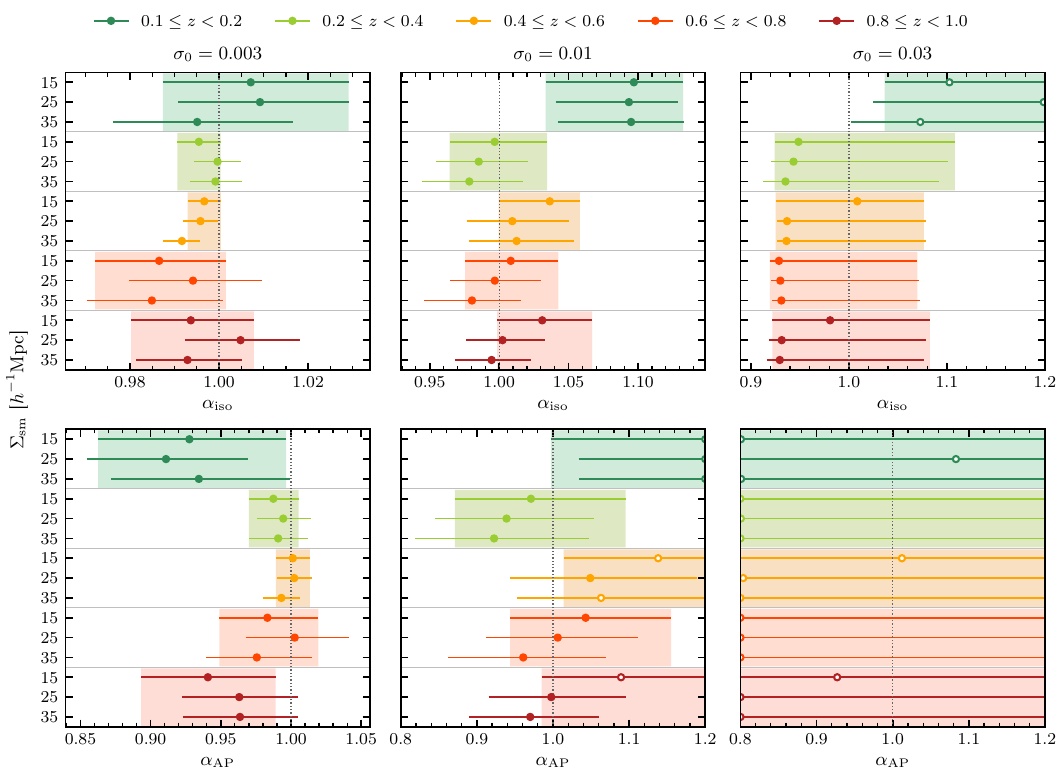}
\caption{\label{fig:robustness_smoothing}Post-reconstruction fits to the mean data vector against the smoothing scale, for $\sigma_0 = 0.003$, $0.01$, and $0.03$ (columns) and for $\aiso$ (upper row) and $\aap$ (lower row), with the damping priors of Table~\ref{tab:priors}, whose centers are raised by $1\Mpch$ for $\Sigma_\perp$ and $2\Mpch$ for $\Sigma_\parallel$ at $35\Mpch$. In each panel the fits at $15$, $25$, and $35\Mpch$ are grouped by redshift bin, and the shaded band shows the $15\Mpch$ interval of each bin. Bars are profile-likelihood intervals. Open markers flag invalid intervals, among them every $\aap$ fit at $\sigma_0 = 0.03$. Dotted lines mark the true value, and the horizontal range differs between panels. The marker is the best fit, which lies near one end of the interval when the likelihood is flat.}
\end{figure*}

Figures~\ref{fig:robustness_choices_iso} and~\ref{fig:robustness_choices_ap} show $\aiso$ and $\aap$ for the five variants. Figure~\ref{fig:robustness_smoothing} shows the dependence on the smoothing scale at $15$, $25$, and $35\Mpch$ for $\sigma_0 = 0.003$, $0.01$, and $0.03$ in all five bins. These fits are separate from the reference analysis, and each smoothing scale, including $15\Mpch$, has its own covariance. At $35\Mpch$ the centers of the damping priors are raised by $1\Mpch$ for $\Sigma_\perp$ and $2\Mpch$ for $\Sigma_\parallel$. Variants (ii) to (v) shift both dilations by at most $0.86$ times the half-width of the reference fit and change the half-widths by factors between $0.74$ and $1.39$, with the largest widening from the flat damping priors in BGS1. In the reference fits both dilations lie within $1.8\sigma$ of the true value in every bin. For smoothing scales of $15$, $25$, and $35\Mpch$ at $\sigma_0 = 0.003$, the fits to the mean data vector keep $\aiso$ within $1.6\%$ of the true value in every bin.

\ActivateWarningFilters[endfloats]
\clearpage
\bibliography{bao}

\end{document}